\documentclass[a4paper,UKenglish,cleveref, autoref, authorcolumns]{lipics-v2021}

\hideLIPIcs  

\usepackage{multirow}
\usepackage[noend]{algorithm,algorithmic}

\newtheorem{wspd}{WSPD-Property}
\Crefname{wspd}{WSPD-Property}{WSPD-Properties}

\usepackage{xpatch}
\usepackage{apptools}
\usepackage[symbol]{footmisc}

\newtheoremstyle{cited}
{\topsep}
{\topsep}
{\itshape}
{}
{\textcolor{lipicsGray}{$\blacktriangleright$}\nobreakspace\sffamily\bfseries}
{}
{.5em}
{\thmname{#1}\thmnumber{ #2}{ \normalfont\thmnote{#3}}.}
\theoremstyle{cited}
\newtheorem{citedlemma}[theorem]{Lemma}
\crefname{citedlemma}{Lemma}{Lemmas}
\Crefname{citedlemma}{Lemma}{Lemmas}
\newtheorem{citedtheorem}[theorem]{Theorem}
\crefname{citedtheorem}{Theorem}{Theorems}
\Crefname{citedtheorem}{Theorem}{Theorems}

\DeclareMathOperator*{\odil}{odil}
\newcommand{\oriented}[1]{\overrightarrow{#1}}
\newcommand{\bigo}{\ensuremath{\mathcal{O}}}

\newcommand{\niceremarkcolor}[4]{}

\title{Sparse Oriented Spanners in Metric Spaces} 

\author{Sujoy Bhore}{Indian Institute of Technology Bombay, India}{sujoy@cse.iitb.ac.in}{https://orcid.org/0000-0003-0104-1659}{supported in part by ANRF ARG-MATRICS, Grant 002465.}
\author{Ahmad Biniaz}{University of Windsor, Canada}{abiniaz@uwindsor.ca}{https://orcid.org/0000-0002-6396-4494}{}
\author{Kevin Buchin}{TU Dortmund University, Germany}{kevin.buchin@tu-dortmund.de}{https://orcid.org/0000-0002-3022-7877}{}
\author{Jean-Lou De Carufel}{University of Ottawa, Canada}{jdecaruf@uottawa.ca}{https://orcid.org/0000-0002-6734-8234}{}
\author{Antonia Kalb}{TU Dortmund University, Germany}{antonia.kalb@tu-dortmund.de}{https://orcid.org/0009-0009-0895-8153}{}
\author{Anil Maheshwari}{Carleton University, Ottawa, Canada}{anil@scs.carleton.ca}{https://orcid.org/0000-0002-1274-4598}{}
\author{Saeed Odak}{Aalto University, Espoo, Finland}{Saeed.Odak@gmail.com}{https://orcid.org/0009-0005-6290-0965}{}
\author{Carolin Rehs}{ TU Dortmund University, Germany \and TU Eindhoven, The Netherlands\and \url{https://carolin.rehs.me/}}{carolin.rehs@tu-dortmund.de}{https://orcid.org/0000-0002-8788-1028}{partly supported by the PRIME program{me} of the German Academic Exchange Service (DA{AD}) with funds from the German Federal Ministry of Research, Technology and Space (BM{F}TR)}
\author{Michiel Smid}{Carleton University, Ottawa, Canada}{michiel@scs.carleton.ca}{https://orcid.org/0000-0003-3683-9054}{}

\authorrunning{Bhore, Biniaz, Buchin, De Carufel, Kalb, Maheshwari, Odak, Rehs, Smid} 

\Copyright{Sujoy Bhore, Ahmad Biniaz, Kevin Buchin, Jean-Lou De Carufel, Antonia Kalb, Anil Maheshwari, Saeed Odak,  Carolin Rehs, Michiel Smid} 



\category{} 

\relatedversion{A preliminary version of this paper appeared in 34th Annual European Symposium
	on Algorithms (ESA 2026)~\cite{BhoreBBCKMORS.ESA26}.} 

\funding{\textit{Ahmad Biniaz}, \textit{Jean-Lou De Carufel}, \textit{Anil Maheshwari}, \textit{Michiel Smid}: supported in part by the Natural Sciences and Engineering Research Council of Canada (NSERC).}

\nolinenumbers 

\begin{document}
	
	\maketitle
	
	\begin{abstract}
		Oriented spanners were presented at ESA'23 as an extension of the well-researched geometric spanners: Given a set $P$ of points in a metric space and an oriented graph $\overrightarrow{G}$, the oriented dilation of two points $p,q \in P$ is the length of the shortest closed walk in $\overrightarrow{G}$ containing $p$ and $q$ divided by the minimum perimeter triangle of $p$ and $q$. 
		The graph $\overrightarrow{G}$ is called an oriented $t$-spanner, if the maximum dilation over all pairs of points in $P$ is at most $t$.
		
		
		This paper presents the first constructions of sparse oriented spanners for metric spaces beyond the Euclidean space. 
		Given an orientation of the complete graph (i.e.\ a tournament) with dilation~$t$ on $n$ points that satisfies an additional short-cycle property, we show how to extract a $(t+\varepsilon)$-spanner with $\mathcal{O}(m)$ edges in $\mathcal{O}(mn^2+T(n))$ time. This algorithm applies to any metric space  that admits a well-separated pair decomposition with $m$ pairs computable in $T(n)$ time. 
		We supplement this with an improved construction of tournaments for metric point sets, obtaining dilation $3/2$  in $\mathcal{O}(n^3\log n)$ time. 
		This improves the previously known upper bound of $2$ and matches the known lower bound of $3/2$, which we show to hold also for point sets in doubling spaces. Thus, the worst-case dilation of a minimum oriented dilation spanner is exactly $3/2$. 
		Combined,  for $n$ points in a metric space with constant doubling dimension $\mathrm{d}$, our results yield a $(3/2 + \varepsilon)$-spanner with $(1/\varepsilon)^{\mathcal{O}(\mathrm{d})}n$ edges computable in $(1/\varepsilon)^{\mathcal{O}(\mathrm{d})}n^3 + \mathcal{O}(n^3\log n)$ time using $\mathcal{O}(n^3)$ space, or a $(5/3 + \varepsilon)$-spanner computable in $(1/\varepsilon)^{\mathcal{O}(\mathrm{d})}n^3$ time using $\mathcal{O}(n^2)$ space. 
		This improves the dilation over the $(2+\varepsilon)$-spanner for Euclidean point sets presented at SoCG'25 while applying to more general metric spaces.
		
		Moreover, we generalize the known $(2+\varepsilon)$-spanner to doubling spaces. In particular, 
		an oriented $(2+\varepsilon)$-spanner with $\mathcal{O}(\varepsilon^{-\mathrm{d}}n)$ edges can be constructed in $(1/\varepsilon)^{\mathcal{O}(\mathrm{d})}n \log n$ time using $\mathcal{O}(\varepsilon^{-\mathrm{d}}n)$ space.
		
		Since the oriented dilation can be dominated by one pair of points, we also consider the oriented average dilation, which is the sum over the oriented dilation of all pairs of points divided by the number of pairs. While oriented $(1+\varepsilon)$-spanners are not possible for every point set, we present an algorithm that computes a spanner with average dilation $1+\varepsilon$ for point sets in a metric space of constant doubling dimension $\mathrm{d}$: More concretely, our algorithm computes an oriented spanner with average dilation at most  $1 + \mathcal{O}(1/s)+s^{\mathcal{O}(\mathrm{d})}/n$ with $s^{\mathcal{O}(\mathrm{d})} n $ edges in $s^{\mathcal{O}(\mathrm{d})} n \log n $  time and $s^{\mathcal{O}(\mathrm{d})} n$ ~space, where $s$ is any sufficiently large number that may depend on $n$. 
	\end{abstract}
	
	\section{Introduction}
	
	Geometric spanners are sparse graphs that efficiently approximate all pairwise distances of a point set. They are widely used in applications such as transportation networks, motion planning, and distributed systems, which occur in Euclidean as well as more general metric spaces. In particular, metrics with bounded doubling dimensions can be used for ad hoc and communication networks, where distances often obey doubling-like properties, and robot motion planning, where configuration spaces might be high-dimensional, but structured. 
	
	The concept of oriented spanners was introduced at ESA'23~\cite{BuchinGKPRRW26.ESA23} as a natural extension of (directed) geometric spanners. In many applications it is desirable to avoid bidirectional edges: for example, in road networks, one-way tracks may be necessary due to space limitations (e.g., in city centers); in motion planning, it can simplify collision avoidance; and in ad hoc networks, it can represent a transmitter-receiver relation.

	
	Undirected spanners have been studied for decades and sparse spanners with small dilation are well known. 
	Already in 1987, the Delaunay triangulation was shown to be a plane 5.08-spanner~\cite{dobkin1990delaunay} in $\mathbb{R}^2$, which has been improved ever since, up to 1.998 at SOCG'11~\cite{Xia13Stretch}.  
	(See \cite{Bose.2013} for a survey on plane spanners and \cite{Narasimhan.2007} for a survey on geometric spanner networks in the Euclidean space.) 
	For spanners with bounded degree and low weight, the Greedy spanner was presented in 1990~\cite{althofer1993sparse}, giving a $t$-spanner of size $\bigo(n)$ for any constant $t$ in $\mathbb{R}^d$ and later extended to doubling metrics~\cite{BorradaileLW19.doublingspanner,FiltserS.doublingspanner}. 
	Further results on bounded-degree spanners for doubling metrics were obtained in~\cite{ChanGMZ16.doublingspanner}, while additional constructions of light spanners appear in~\cite{Gottlieb.doublingspanner}.
	Using the well-separated pair decomposition~(WSPD), introduced by Callahan and Kosaraju~\cite{CallahanKosaraju95WSPD}, a $(1+\varepsilon)$-spanner with $\bigo(n)$ edges can be obtained in $\bigo(n\log n)$ time for Euclidean point sets as well as for point sets in doubling spaces~\cite{Peled05.WSPD}. 
	
	In contrast, only initial results for oriented spanners are known at this point. With their introduction at ESA'23~\cite{BuchinGKPRRW26.ESA23}, the authors provided results for Euclidean $1$-dimensional point sets and for Euclidean $2$-dimensional point sets in convex position. 
	They also present a $2$-spanner for any metric point set by orienting the complete graph greedily. 
	%
	At SOCG'25, a first algorithm to compute a sparse spanner with constant dilation has been presented: In \cite{BuchinKMOSRW25.SoCG}, the authors give a $(2+\varepsilon)$-spanner with a linear number of edges for Euclidean point sets.
	
	
	In this paper, we present two new algorithms to compute \emph{tournaments}, i.e.\ an orientation of a complete graph: a tournament with dilation $3/2$ in $\bigo(n^3\log n)$ time and $\bigo(n^3)$ space and dilation $5/3$ in $\bigo(n^3)$ time and $\bigo(n^2)$ space. 
	We present an algorithm that sparsifies a tournament, yielding a $(3/2+\varepsilon)$-spanner with a linear number of edges in $\bigo(n^3\log n)$ time and $\bigo(n^3)$ space, or a sparse $(5/3+\varepsilon)$-spanner in $\bigo(n^3)$ time and $\bigo(n^2)$ space.
	Furthermore, for point sets in doubling spaces, we generalize the $(2+\varepsilon)$-spanner from \cite{BuchinKMOSRW25.SoCG}. While this admits a higher dilation, the algorithm runs in $\bigo(n \log n)$ time and only needs $\bigo(n)$ space. 
	
	
	Although in the undirected case $(1+\varepsilon)$-spanners with $\bigo(n)$ edges are known for metric spaces with constant doubling dimension, we cannot hope to obtain oriented spanners with dilation nearly $1$: 
	We prove a lower bound of $1.5$ for point sets in doubling spaces.
	Since our tournament has dilation $3/2$, this bound is tight, and our construction of a $(3/2+\varepsilon)$-spanner closes the gap between the known worst-case dilation for any point set and our sparse $(3/2+\varepsilon)$-spanners are worst-case optimal up to~$\varepsilon$. 
	
	As the (standard notion of) dilation of a graph is not robust to outliers, considering the average dilation of a grap, , defined as the mean over all pairs of points,  may provide meaningful information on the network. 
	Average dilation has been considered before in the context of undirected spanners: For points in $\mathbb{R}^d$, an undirected spanner with average dilation $1+\bigo((\log n/n)^{1/d})$ and $\bigo(n)$ edges can be computed in $\bigo(n\log n)$ time~\cite{DujmovicMS15.avgdil}.
	In this paper, we construct a sparse oriented spanner with average dilation $1+\varepsilon$ for constant $\varepsilon > 0$ even for point sets in doubling spaces.

	\subsection{Technical Overview / Our Contribution}
	
	
	\subparagraph*{Tournaments {\normalfont (\Cref{sec:tournament})}}
	As mentioned before, there are point sets for which
	no oriented spanner with dilation $1$ is possible, not even an orientation of a complete graph. 
	In~\cite{BuchinGKPRRW26.ESA23}, the authors give a cubic time construction of a tournament of dilation~$2$.  
	In the conference version of this paper~\cite{BhoreBBCKMORS.ESA26}, we presented a greedy algorithm that computes a tournament with dilation $5/3$ in $\bigo(n^3)$ time and $\bigo(n^2)$ space. 
	In this version, we present a new greedy algorithm that computes, for any metric point set of size~$n$, a tournament with dilation $3/2$ in $\bigo(n^3\log n)$ time and $\bigo(n^3)$ space. This matches the lower bound shown in~\cite{BuchinKRS24.EuroCG}. 
	
	Our tournament with dilation $3/2$ is greedily constructed: In each step, it considers the $3$- and $4$-cycles that can be oriented consistently and whose length is at most $3/2|\Delta^*(p,q)|$ for each of their unoriented edges $pq$, and it orients a shortest of them consistently. Hence, once an edge $pq$ is oriented, it lies on a consistently oriented cycle of length at most $3/2|\Delta^*(p,q)|$. 
	The main part of the analysis shows that every edge gets oriented. 
	With suitable priority queues, the algorithm runs in $\bigo(n^3\log n)$ time.

	\subparagraph*{Spanners of linear size {\normalfont (\Cref{sec:sparse-spanners})}} 
	We present a construction by sparsifying a tournament while (almost) preserving its dilation. 
	More concretely, given any set $P$ of $n$ points and a tournament on $P$ such that for every $p,q \in P$ there is an oriented cycle through $p$ and $q$ with $c= \bigo(1)$ edges which is at most a factor $t$ longer than their minimum perimeter triangle, we construct an oriented $(t+\varepsilon)$-spanner for $P$ with $\bigo(n)$ edges in $\bigo(n^3)$ time and $\bigo(n^2)$ space. 
	
	We achieve this result by extracting a linear number of cycles from the tournament, each containing at most $c$ edges, ensuring short closed walks between all pairs of points. We identify these cycles using the WSPD. 
	As this is the only limiting component, the algorithm applies to point sets in any metric space that admits a WSPD, such as the Euclidean space~\cite{CallahanKosaraju95WSPD}, the unit-disk graph metric~\cite{Gao03.WSPD}, or metric spaces with constant doubling dimension~\cite{Peled05.WSPD,Talwar04.WSPD}. 
	
	Plugging in our results for tournaments, we can compute an oriented $(3/2 + \varepsilon)$- or $(5/3 + \varepsilon)$-spanner with $\bigo(n)$ edges in $\bigo(n^3\log n)$ time and $\bigo(n^3)$ space, respectively $\bigo(n^3)$ time and $\bigo(n^2)$ space. 
	
	In \cite{BuchinKMOSRW25.SoCG}, a spanner for Euclidean spaces is presented that requires less runtime and space while increasing the dilation by at most~$1/2$. 
	We generalize this result to doubling spaces. In particular, we construct a $(2+\varepsilon)$-spanner with $\bigo(n)$ edges in $\bigo(n\log n)$ time and $\bigo(n)$ space for point sets in a metric space of constant doubling dimension. 
	The algorithm from  \cite{BuchinKMOSRW25.SoCG} relies on approximating the minimum perimeter triangle containing two given query points, but their solution is specific to Euclidean spaces; we adapt it to also apply to doubling spaces.
	
	\subparagraph*{Average dilation spanners {\normalfont (\Cref{sec:avg-spanner})}} 
	While the average dilation of undirected spanners has been considered before, this paper is the first to consider the oriented average dilation of a spanner. 
	For $n$ points in a metric space with constant doubling dimension $\mathrm{d}$ and a sufficiently large real number $s$, we provide an algorithm that computes an oriented spanner with average dilation~$1+\bigo(1/s)+s^{\bigo(\mathrm{d})}/n$ and $s^{\bigo(\mathrm{d})} n$~edges  in $s^{\bigo(\mathrm{d})} n \log n$~time and $s^{\bigo(\mathrm{d})} n$~space. 
	
	Our approach again relies on a WSPD. A natural idea is to add, for each well-separated pair $\{A,B\}$, oriented edges between $A$ and $B$ in both directions. 
	Although intuitive, this fails for singleton-singleton pairs. 
	However, since only $s^{\bigo(\mathrm{d})} n$ such pairs exist, their effect on the average dilation remains insignificant once constant oriented dilation is guaranteed for them. 
	The key task is to ensure an oriented dilation of $1+\bigo(1/s)$ across all non-singleton-singleton pairs, which our construction achieves. 
	This yields the desired average-dilation spanner.

	\section{Preliminaries}
	\label{preliminiaries}
	
	Let $(P,|\cdot|)$ be a finite metric space, and let $p$ and $q$ be two distinct points in $P$. We denote by $|pq|$ the distance of $p$ and $q$. The \emph{shortest  cycle} through $p$ and $q$ in the complete undirected graph on $P$ is denoted by $\Delta^*(p,q)$. This cycle is the triangle $\Delta_{pqx}$ with  
	$ x = \underset{x\in P \setminus \{p,q\}}{\arg\min} |px| + |qx| 
	$. 
	
	Let $\oriented{G}=(P,\oriented{E})$  be an \emph{oriented graph} on $P$ such that its underlying undirected graph is simple (in particular this means that if $(p,q)\in \oriented{E}$ then  $(q,p)\notin\oriented{E}$). In other words, the oriented graph $\oriented{G}=(P,\oriented{E})$ is an \emph{orientation} of an undirected simple graph.
	
	For the points $p_1,\ldots,p_k\in P$, we write $p_1\rightarrow p_2\rightarrow \ldots\rightarrow p_k$ for the walk $W$ that visits these points in this order. Its length is denoted by $|W|$, which is the sum of the length of its edges. 
	A cycle with $k$ edges is called a \emph{$k$-cycle}. 
	
	For two distinct points $p,q$, let $C_{\oriented{G}}(p,q)$ be the \emph{shortest closed walk} through $p$ and $q$ in~$\oriented{G}$. 
	If there is no such walk, then $| C_{\oriented{G}}(p,q) | = \infty$. 
	
	\begin{definition}[oriented dilation]\label{def:odilation}
		Let $(P,|\cdot|)$ be a metric space and let $\oriented{G}$ be an oriented graph with vertex set $P$. 
		The  \emph{oriented dilation} of two distinct points $p,q\in P$ is defined as
		\begin{equation*}
			{\odil}_{\oriented{G}} (p,q)=\frac{|C_{\oriented{G}}(p,q)|}{|\Delta^*(p,q)|}.
		\end{equation*}
		The oriented dilation of $\oriented{G}$ is defined as 
		$\odil(\oriented{G})=\underset{ p,q\in P}{\max} \; {\odil}_{\oriented{G}}(p,q)$. 
	\end{definition}
	
	We call an oriented graph $\oriented{G}$ with oriented dilation at most $t$ an \emph{oriented $t$-spanner}. 
	
	An orientation $\oriented{K}$ of the complete undirected graph on $P$ is called a \emph{tournament} on $P$. 
	
	\begin{observation}
		Let $(P,|\cdot|)$ be a metric space and $\oriented{K}$ a tournament on $P$. For any two distinct points $p,q\in P$, the shortest closed walk $C_{\oriented{K}}(p,q)$ is a cycle.
	\end{observation}
	
	
	In this paper, we often orient cycles \emph{consistently}, meaning that their oriented edges form a cycle. 
	Our algorithms maintain a partial orientation, in which only some edges are oriented. 
	A cycle $C=p_1\rightarrow \ldots\rightarrow p_k\rightarrow p_1$ is \emph{compatible} if the still undirected edges of $C$ can be oriented such that $C$ is oriented consistently.
	\emph{Completing} a compatible cycle $C$ means to orient all unoriented edges of $C$ in the direction of $C$. Afterwards, $C$ is oriented consistently.
	If one edge of a triangle is already oriented, there is exactly one way to complete the consistent orientation. 
	If two edges $pq$ and $pr$ of a triangle $\Delta_{pqr}$ are already oriented, consistency requires that they form either the path $p\rightarrow q \rightarrow r$ or its reverse. 
	
	\begin{definition}[oriented average dilation]
		Let $(P,|\cdot|)$ be a metric space and let $\oriented{G}$ be an oriented graph with vertex set $P$. 
		The oriented average dilation of $\oriented{G}$ is defined as 
		\[\frac{1}{\binom{n}{2}}   \sum_{p,q\in P} {\odil}_{\oriented{G}}(p,q).\]
	\end{definition}
	
	\subsection{Growth-Restricted Metrics}
	
	The \emph{doubling dimension} of a metric formalizes a packing property. Intuitively, it captures the ``volume growth'' of a metric space.
	A space has doubling dimension $\mathrm{d}$ if every ball of radius $r$ can be covered by $2^{\mathrm{d}}$ balls of radius $r/2$. 
	We call it  a \emph{doubling space}, if $\mathrm{d}$ is constant. 
	
	Metrics of bounded doubling dimension include many spaces arising in applications, such as low-dimensional Euclidean metrics. Numerous algorithmic techniques can be tailored to run efficiently on growth-restricted metrics (see \cite{Peled05.WSPD,KrauthgamerL.doubling} for applications).
	
	\subsection{Well-Separated Pair Decomposition}
	
	The \emph{well-separated pair decomposition}~(WSPD) serves as a tool to solve various distance problems on low-dimensional point sets. 
	Intuitively, it breaks all $\binom{n}{2}$ pairs of points down to $\bigo(n)$ subsets that approximate the complete graph. 
	See \cite{Smid18} for a survey.
	
	For a real number $s>0$, two point sets $A$ and $B$ form an \emph{$s$-well-separated pair}, if $A$ and $B$ can each be covered by balls of the same radius, say $\rho$, such 
	that the distance between the balls is at least $s \cdot \rho$. 
	An $s$-\emph{well-separated pair decomposition} for a point set $P$ is a sequence of $s$-well-separated pairs $\{A_i,B_i\}$, such that $A_i,B_i\subseteq P$, $A_i \cap B_i = \emptyset$
	and for any two points $p,q \in P$, there is a unique index $i$ such that $p \in A_i$ and $q \in B_i$, or $p \in B_i$ and $q \in A_i$.
	
	
	Callahan and Kosaraju~\cite{CallahanKosaraju95WSPD} introduced the WSPD for point sets in Euclidean spaces of constant dimension. The WSPD has been generalized to more general metric spaces, such as the unit-disk graph metric~\cite{Gao03.WSPD} and doubling spaces~\cite{Peled05.WSPD,Talwar04.WSPD}. 
	
	\begin{lemma}[Har-Peled and Mendel~\cite{Peled05.WSPD}] \label{theo:wspd-doubling}
		Let $P$ be a set of $n$ points in a metric space with doubling dimension~$\mathrm{d}$, and let $s>0$ be a real number. 
		An $s$-WSPD for $P$ consisting of $s^{\bigo(\mathrm{d})}n$ pairs can be constructed in $s^{\bigo(\mathrm{d})}n+ 2^{\bigo(\mathrm{d})} n \log n$ time.
	\end{lemma}
	
	The following properties apply for any WSPD regardless of the metric. 
	
	\begin{wspd}[Smid~\cite{Smid18}]\label{theo:wspd-properties}
		Let $s>0$ be a real number and let $\{A,B\}$ be an $s$-well-separated pair. For points $a,a'\in A$ and $b,b'\in B$, it holds that
		\begin{enumerate}[(i)]
			\item $|aa'|\leq 2/s\cdot |ab|$, and
			\item $|a'b'|\leq (1+4/s)\cdot |ab|$.
		\end{enumerate}
	\end{wspd}
	
	In \Cref{sec:avg-spanner}, we process the well-separated pairs in  a certain order:  
	We sort the pairs $\{A_i,B_i\}$ ascending by the distances of two arbitrary points $a\in A_i$ and $b\in B_i$. 
	Such an ordering is common in inductive proofs for WSPD based algorithms (see~\cite{Smid18}). These proofs make use of  the subsequent property, which follows directly from \Cref{theo:wspd-properties}.  
	
	\begin{wspd}\label{theo:wspd-sorting}      
		Let $s>4$, and let $\{A_i,B_i\}$ for $1\leq i \leq m$ denote the pairs of an $s$-WSPD for a point set $P$, sorted by ascending distance between arbitrary points $a_i\in A_i$ and $b_i\in B_i$. 
		For $p,q$ two distinct points in $P$, let $\{A_j,B_j\}$  and $\{A_k,B_k\}$  be well-separated pairs such that $p\in A_j$ and $q\in B_j$ and $p,q\in A_k$. 
		Then it holds $j<k$.
		
		\noindent (Note that the index $j$ is unique, whereas multiple indices may satisfy the condition for $k$.) 
	\end{wspd}
	
	\subsection{Approximate Nearest Neighbor Queries}\label{sec:ANN}
	
	For a metric space  $(P,|\cdot|)$, we preprocess $P$ to support fast \emph{approximate nearest neighbor} queries. For any query point $q$, the algorithm returns a point $q'\in P$ such that \linebreak
	$|qq'| \leq (1+\varepsilon) \cdot |qq^*|$, where $q^*$ is closest point to $q$ in $P$.
	
	Such queries for doubling spaces have been studied in several works, including \cite{Peled05.WSPD,KrauthgamerL.doubling,KRAUTHGAMER2005262.ann}. 
	In this paper, we need a data structure for a \emph{dynamic} point set:
	
	\begin{lemma}[Cole and Gottlieb \cite{CG06.ann,gottlieb09.ann}]\label{theo:nearest-neighbor-query}
		Let $P$ be a set of $n$ points in a metric space with doubling dimension $\mathrm{d}$. 
		A data structure of size $\bigo(n)$ can be constructed in $2^{\bigo(\mathrm{d})} n \log n$ time that supports the following operations:
		\begin{itemize}
			\item Given a real number $\varepsilon >0$ and a query point $q$, return a $(1+\varepsilon)$-approximate nearest neighbor of $q$ in $P$ in $2^{\bigo(\mathrm{d})}\log n+(1/\varepsilon)^{\bigo(\mathrm{d})}$ time.
			\item Inserting a point into $P$ and deleting a point from $P$ in $2^{\bigo(\mathrm{d})}\log n$ time.
		\end{itemize}
	\end{lemma}
	
	\section{Tournaments}\label{sec:tournament}
	
	In this section, we present two greedy algorithms that orient the complete graph on a given metric point set. 
	In \Cref{sec:3-2-tournament}, we compute a tournament with dilation $3/2$, which is best possible for metric point sets. 
	In \Cref{sec:5-3-tournament}, we compute a tournament with dilation $5/3$ using less time and space. Both algorithms guarantee a cycle through any two points $p$ and $q$, whose length is at 
	most factor $3/2$, respectively $5/3$, larger than $ \Delta^*(p,q)$ and that contains at most four edges.  This property is relevant for the sparsification algorithm in \Cref{sec:dense-to-sparse}. The bound of four edges cannot be replaced by three, since every tournament on four points has a pair of points that is not contained in a consistently oriented triangle.
	
	\subsection{Tournament with Dilation $3/2$}\label{sec:3-2-tournament}
	
	In this subsection, we prove the following result. 
	
	\begin{theorem}
		\label{theo:3-2-alg-complete-graph}
		For every metric space $(P, | \cdot |)$ with $n$ points, an 
		orientation $\oriented{K}$ of the complete graph on $P$ can be 
		computed such that 
		\begin{itemize} 
			\item the oriented dilation of $\oriented{K}$ is at most $3/2$, and 
			\item for any two distinct points $p$ and $q$ in $P$, there exists a 
			cycle through $p$ and $q$ in $\oriented{K}$, whose length is at 
			most $3/2 | \Delta^*(p,q)|$ and that contains at most four edges.  
		\end{itemize} 
		Such an orientation can be computed in $\bigo(n^3\log n)$ time using $\bigo(n^3)$ space.  
		Moreover, the worst-case dilation of a minimum dilation spanner on a finite metric space is $3/2$.
	\end{theorem}
	
	The upper bound on the worst-case dilation follows from the first part of \Cref{theo:3-2-alg-complete-graph}. 
	The matching lower bound is shown in~\cite{BuchinKRS24.EuroCG}.
	
	Our greedy algorithm maintains a partial orientation of the complete graph on $P$.
	By $\oriented{E}$, we denote the set of edges that are oriented at a given moment of the algorithm. Let $\oriented{G}$ be the current graph, i.e., the complete graph on $P$ in which the edges of $\oriented{E}$ are oriented and all other edges are still unoriented.
	The algorithm only considers $3$- and $4$-cycles in $\oriented{G}$.
	A compatible cycle $C$ is \emph{admissible} if (i) it contains at least one unoriented edge and (ii) $|C|\leq 3/2\, |\Delta^*(p,q)|$ holds for every unoriented edge $pq$ of $C$.
	A min-priority queue $\mathcal{Q}$ maintains all $3$- and $4$-cycles in $\oriented{G}$ that are admissible, keyed by their length.
	
	The algorithm works as follows:
	\begin{enumerate}
		\item Start without any oriented edge and insert all admissible $3$- and $4$-cycles into $\mathcal{Q}$.
		\item As long as $\mathcal{Q}$ is not empty, remove a shortest cycle $C$ from $\mathcal{Q}$ and complete it. 
		\item[] Then, update $\mathcal{Q}$: Remove the cycles that are not admissible anymore, and insert the $3$- and $4$-cycles that have become admissible.
	\end{enumerate}
	Each iteration orients at least one edge, and orientations never change, so there are at most $\binom{n}{2}$ iterations.
	By precomputing $|\Delta^*(p,q)|$  for all pairs $p,q$, we can check in constant time whether a $3$- or $4$-cycle is admissible.
	Thus, if we update $\mathcal{Q}$ naively by checking all $\bigo(n^4)$ $3$- and $4$-cycles in each iteration, the algorithm takes $\bigo(n^6)$ time in total.
	In the runtime analysis below, we reduce this to $\bigo(n^3\log n)$ time.
	
	\subsubsection*{Correctness}
	
	Let $\oriented{K}$ be the graph returned by the algorithm.
	Since we complete only admissible cycles and orientations never change,  it holds $\odil_{\oriented{K}}(p,q)\leq 3/2$ for each edge $pq$ that is oriented by the algorithm. Thus, the core of the correctness proof is to show that the algorithm orients every edge (\Cref{lem:3-2-all-oriented}).
	
	Each iteration completes an admissible $3$- or $4$-cycle of minimum length; we say that this cycle is \emph{chosen} by the algorithm. 
	The queue $\mathcal{Q}$ contains the currently admissible $3$- and $4$-cycles in $\oriented{G}$. Thus, $\mathcal{Q}$ is not static and it is not obvious that the chosen cycles are extracted in sorted order, since newly inserted cycles could be shorter than previously chosen cycles.
	The following lemma shows that this does not happen. We use it repeatedly to compare cycles that are chosen in different iterations.
	
	\begin{lemma}\label{lem:3-2-monotone}
		The lengths of the cycles chosen by the algorithm are non-decreasing.
	\end{lemma}
	\begin{proof}
		Let $C$ be a cycle chosen by the algorithm, and let $C'$ be the cycle chosen next. Assume for contradiction that $|C'|<|C|$.
		No edge is oriented between the completion of $C$ and the choice of $C'$. Thus, $C'$ is admissible immediately after $C$ is completed.
		Immediately before $C$ was completed, $C'$ was compatible and contained an unoriented edge.
		Let $pq$ be an edge of $C'$ that was unoriented before $C$ was completed.
		If $pq$ is still unoriented, then $|C'|\leq 3/2|\Delta^*(p,q)|$, since $C'$ is admissible.
		Otherwise, $pq$ is an unoriented edge of $C$ and it holds $|C'|<|C|\leq 3/2|\Delta^*(p,q)|$, since $C$ was admissible.
		Hence, $C'$ was admissible and shorter than $C$ when $C$ was chosen.
	\end{proof}
	
	The algorithm only considers $3$- and $4$-cycles. In the proof of \Cref{lem:3-2-all-oriented}, however, we construct a compatible $5$-cycle whose only unoriented edge is the edge we want to orient. The following lemma shows that such a $5$-cycle can be shortcut to a compatible $3$- or $4$-cycle.
	
	\begin{lemma}\label{lem:3-2-shortcut}
		Let $p_0,p_1,p_2,p_3,p_4$ be five distinct points in $P$ such that $p_0p_1$ is unoriented and the partial orientation $\oriented{G}$ contains the path $\Pi = p_1 \rightarrow p_2 \rightarrow p_3 \rightarrow p_4 \rightarrow p_0$. \linebreak
		There is a compatible $3$- or $4$-cycle that contains $p_0p_1$, whose length is at most $|\Pi|+|p_0p_1|$, and that contains at most one unoriented edge besides $p_0p_1$.
	\end{lemma}
	\begin{proof}
		\Cref{fig:3-2-shortcut} illustrates the three cases.
		
		\begin{figure}[b]
			\begin{minipage}[b]{.31\linewidth}\centering
				\includegraphics[page=1,width=\linewidth]{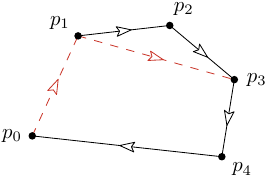}\\[2pt]
				{Case 1}
			\end{minipage}\hfill
			\begin{minipage}[b]{.31\linewidth}\centering
				\includegraphics[page=2,width=\linewidth]{figures/3-2-shortcut.pdf}\\[2pt]
				{Case 2.a}
			\end{minipage}\hfill
			\begin{minipage}[b]{.31\linewidth}\centering
				\includegraphics[page=3,width=\linewidth]{figures/3-2-shortcut.pdf}\\[2pt]
				{Case 2.b}
			\end{minipage}
			\caption{Visualization of \Cref{lem:3-2-shortcut}.}
			\label{fig:3-2-shortcut}
		\end{figure}
		
		\proofsubparagraph{Case 1:} $p_1p_3$ is unoriented or $(p_1,p_3)\in\oriented{E}$
		
		Then, the $4$-cycle 
		$\quad p_0\rightarrow p_1\rightarrow p_3\rightarrow p_4\rightarrow p_0 \quad$ 
		is compatible. Due to $|p_1p_3|\leq |p_1p_2|+|p_2p_3|$, its length is at most $|\Pi|$. Besides $p_0p_1$, only $p_1p_3$ might be unoriented.
		
		\pagebreak
		\proofsubparagraph{Case 2:} $(p_3,p_1)\in\oriented{E}$
		
		\proofsubparagraph{Case 2.a:} $p_0p_3$ is unoriented or $(p_0,p_3)\in\oriented{E}$
		
		Then the triangle 
		$\quad p_1\rightarrow p_0\rightarrow p_3\rightarrow p_1\quad$ 
		is compatible. Due to $|p_0p_3|\leq |p_3p_4|+|p_4p_0|$ and $|p_3p_1|\leq |p_1p_2|+|p_2p_3|$, its length is at most $|\Pi|$. Besides $p_0p_1$, only $p_0p_3$ might be unoriented.
		
		\proofsubparagraph{Case 2.b:} $(p_3,p_0)\in\oriented{E}$
		
		Then the $4$-cycle 
		$\quad p_0\rightarrow p_1\rightarrow p_2\rightarrow p_3\rightarrow p_0\quad$ 
		is compatible, its only unoriented edge is $p_0p_1$ and, due to $|p_3p_0|\leq |p_3p_4|+|p_4p_0|$, its length is at most $|\Pi|$.
	\end{proof}

	The algorithm stops as soon as $\mathcal{Q}$ is empty. A priori, this could happen while some edges are still unoriented, because the length bound may exclude every $3$- or $4$-cycle through such an edge.
	The following lemma shows that this does not happen. It is the core of the correctness proof: Every edge $pq$ is oriented by completing an admissible cycle, whose length is at most $3/2|\Delta^*(p,q)|$.
	
\begin{figure}
		\centering
		\includegraphics{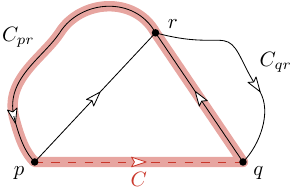}
		\caption{Visualization of Case~3 of \Cref{lem:3-2-all-oriented} for $(p,r),(q,r)\in\oriented{E}$ and $|pr|\geq|qr|$.}
		\label{fig:3-2-common-head}
	\end{figure}

	\begin{lemma}\label{lem:3-2-all-oriented}
		The algorithm orients every edge of the complete graph on $P$.
	\end{lemma}
	\begin{proof}
		Assume for contradiction that the algorithm terminates, i.e., $\mathcal{Q}$ is empty (no admissible $3$- or $4$-cycle), while some edges are unoriented. 
		Let $pq$ be an unoriented edge such that $|\Delta^*(p,q)|$ is minimum among all unoriented edges, and let $r\in P\setminus\{p,q\}$ be a point with $|\Delta_{pqr}|=|\Delta^*(p,q)|$.
		By the choice of $pq$, it holds
		\begin{equation}\label{eq:3-2-min-edge}
			|\Delta_{pqr}|  \leq |\Delta^*(u,v)| \quad \text{for every unoriented edge } uv.
		\end{equation}
		We distinguish cases based on the orientations of $pr$ and $qr$. For each case, we show that there is an admissible $3$- or $4$-cycle.
		
		\proofsubparagraph{Case 1:} $pr$ or $qr$ is unoriented
		
		Then $\Delta_{pqr}$ contains at most one oriented edge. Hence, $\Delta_{pqr}$ is compatible.
		For each unoriented edge $uv$ of $\Delta_{pqr}$, it holds $|\Delta^*(u,v)|\leq|\Delta_{pqr}|$, since $\Delta_{pqr}$ contains $u$ and $v$. Together with \Cref{eq:3-2-min-edge}, we have $|\Delta_{pqr}|=|\Delta^*(u,v)|\leq 3/2|\Delta^*(u,v)|$.
		Thus, $\Delta_{pqr}$ is admissible.
		
		\proofsubparagraph{Case 2:} $(p,r),(r,q)\in\oriented{E}$ or $(q,r),(r,p)\in\oriented{E}$
		
		The only unoriented edge of $\Delta_{pqr}$ is $pq$, and its length is $|\Delta_{pqr}|\leq 3/2|\Delta^*(p,q)|$. Thus, $\Delta_{pqr}$ is admissible. 
		
		\proofsubparagraph{Case 3:} $(p,r),(q,r)\in\oriented{E}$ or $(r,p),(r,q)\in\oriented{E}$
		
		We consider $(p,r),(q,r)\in\oriented{E}$, i.e., both edges have the common head $r$. The case of a common tail is analogous by reversing all directions.
		
		Let $C_{pr}$ and $C_{qr}$ be the chosen cycles that oriented $pr$ and $qr$, respectively. Since a consistently oriented cycle cannot contain two edges with a common head, $pr$ and $qr$ were oriented in different iterations,  i.e., $C_{pr}\neq C_{qr}$.
		
		First, we show that $C_{pr}$ and $C_{qr}$ have length at most $|\Delta_{pqr}|$. 	
		Since the claim is symmetric in $p$ and $q$, we may assume that $C_{pr}$ was chosen before $C_{qr}$.
		By \Cref{lem:3-2-monotone}, it holds $|C_{pr}|\leq|C_{qr}|$.
		Immediately before $C_{qr}$ was completed, $pr$ was the only oriented edge of $\Delta_{pqr}$. Thus, $\Delta_{pqr}$ was compatible.
		If $|\Delta_{pqr}|\leq 3/2|\Delta^*(q,r)|$, then $\Delta_{pqr}$ was admissible (recall that $|\Delta_{pqr}|= |\Delta^*(p,q)|$), and the choice of $C_{qr}$ implies $|C_{qr}|\leq|\Delta_{pqr}|$.
		Otherwise, the admissibility of $C_{qr}$ implies $|C_{qr}|\leq 3/2|\Delta^*(q,r)|<|\Delta_{pqr}|$.
		In both cases, it holds $|C_{pr}|\leq|C_{qr}|\leq|\Delta_{pqr}|$.
		
		Now, we construct an admissible $3$- or $4$-cycle.
		Assume $|pr|\geq|qr|$; otherwise, swap the roles of $p$ and $q$.
		The cycle $C_{pr}$ does not contain $q$:
		If the path from $r$ to $p$ is $r\rightarrow q\rightarrow p$, then $(r,q)\in \oriented{E}$, which contradicts $(q,r)\in\oriented{E}$.
		If the path is $r\rightarrow u\rightarrow w\rightarrow p$, then $u\neq q$, since $(r,q)\notin\oriented{E}$, and $w\neq q$, since $pq$ is unoriented. 
		Let $C$ be the cycle obtained from $C_{pr}$ by replacing the edge $(p,r)$ by the path $p\rightarrow q\rightarrow r$ (see \Cref{fig:3-2-common-head}).
		The cycle $C$ is a $4$- or $5$-cycle, it is compatible, and $pq$ is its only unoriented edge. 
		Since  $|C_{pr}|\leq |\Delta_{pqr}|$, it holds
		\[|C| = |C_{pr}| - |pr| + |pq| + |qr| \leq |\Delta_{pqr}| - |pr| + |pq| + |qr| = 2|pq| + 2|qr| \leq 3/2 |\Delta_{pqr}|,\]
		where the last inequality is equivalent to $|pq|+|qr|\leq 3|pr|$, which follows from $|pq|\leq|pr|+|qr|\leq 2|pr|$ and $|qr|\leq|pr|$.
		
		If $C_{pr}$ is a triangle, then $C$ is a $4$-cycle whose only unoriented edge is $pq$ and whose length is at most $3/2|\Delta^*(p,q)|$. Thus, $C$ is admissible, a contradiction.
		
		If $C_{pr}=p\rightarrow r\rightarrow u\rightarrow w\rightarrow p$ is a $4$-cycle, then $C=p\rightarrow q\rightarrow r\rightarrow u\rightarrow w\rightarrow p$ satisfies the conditions of \Cref{lem:3-2-shortcut} with $p_0=p$, $p_1=q$, $p_2=r$, $p_3=u$, and $p_4=w$.
		Hence, there is a compatible $3$- or $4$-cycle $C'$ with $|C'|\leq|C|\leq 3/2|\Delta^*(p,q)|$ that contains $pq$ and at most one further unoriented edge.
		If this edge exists, then its minimum perimeter triangle has perimeter at least $|\Delta_{pqr}|=|\Delta^*(p,q)|$ by \Cref{eq:3-2-min-edge}. Hence, $|C'|\leq 3/2|\Delta^*(p,q)|$ is at most $3/2$ times this perimeter.
		Thus, $C'$ is admissible, a contradiction.
	\end{proof}
	
	\subsubsection*{Runtime Analysis}
	
	It remains to implement the algorithm in $\bigo(n^3\log n)$ time.
	The $3$-cycles are harmless, since there are only $\binom{n}{3}$ triangles. 
	The obstacle is that there are $\Theta(n^4)$ $4$-cycles.
	We show that only $4$-cycles with exactly one unoriented edge are relevant if ties are broken in favor of $3$-cycles (\Cref{lem:3-2-one-unoriented}). 
	Such a cycle consists of an unoriented edge $pq$, an oriented edge $(q,r)$, and an oriented path with two edges from $r$ to $p$.
	Ideally, we store only one such cycle for every ordered pair $(r,p)$: the one given by a point $q$ that minimizes $|pq|+|qr|$ and by a shortest path.
	However, whether such a cycle is admissible depends on $|\Delta^*(p,q)|$ and thus on $q$, so this point $q$ does not necessarily yield an admissible cycle.
	Therefore, we first show that the length condition never has to be checked (\Cref{lem:3-2-length-condition}).
	
	Recall that an admissible cycle is compatible, contains at least one unoriented edge, and satisfies a length condition for each of its unoriented edges.
	The following lemma shows that, for the shortest cycles, the length condition holds automatically.
	
	\begin{lemma}\label{lem:3-2-length-condition}
		Let $\ell$ be the minimum length of all admissible $3$- or $4$-cycles. Then every compatible cycle that contains an unoriented edge and has length at most $\ell$ is admissible.
		In particular, among the compatible $3$- and $4$-cycles that contain an unoriented edge, the shortest ones are exactly the shortest admissible $3$- and $4$-cycles.
	\end{lemma}
	\begin{proof}
		Assume the algorithm may choose the admissible $3$- or $4$-cycle $C$ with $|C|=\ell$. 
		Let $pq$ be an edge that is unoriented at the beginning of this iteration.
		By \Cref{lem:3-2-all-oriented}, $pq$ gets oriented when some chosen cycle $C_{pq}$ is completed, where $C_{pq}=C$ or $C_{pq}$ is chosen after $C$. When $C_{pq}$ is chosen, it is admissible and $pq$ is one of its unoriented edges, so $|C_{pq}|\leq 3/2|\Delta^*(p,q)|$. By \Cref{lem:3-2-monotone}, it holds $\ell=|C|\leq |C_{pq}|$.
		Hence, $\ell\leq 3/2|\Delta^*(p,q)|$ holds for every unoriented edge $pq$.
		
		Now, let $C'$ be a compatible cycle that contains an unoriented edge and satisfies $|C'|\leq \ell$. Then $|C'|\leq 3/2|\Delta^*(p,q)|$ holds for every unoriented edge $pq$ of $C'$, i.e., $C'$ is admissible.
		In particular, no compatible $3$- or $4$-cycle that contains an unoriented edge is shorter than $\ell$, and every such cycle of length $\ell$ is admissible.
	\end{proof}
	
	By \Cref{lem:3-2-length-condition}, it suffices to find, in each iteration, a shortest $3$- or $4$-cycle that is compatible and contains an unoriented edge.
	A cycle that has lost this property is incompatible or fully oriented, and therefore never regains it.\\
	
	To reduce the number of $4$-cycles, we break ties in favor of $3$-cycles, i.e., if several admissible cycles have minimum length and one of them is a $3$-cycle, then we complete a $3$-cycle. Since the correctness proof holds for any choice among the shortest cycles in $\mathcal{Q}$, the bound on the dilation is not affected.
	With this rule, a $4$-cycle is chosen only if it is shorter than every compatible $3$-cycle that contains an unoriented edge.
	The following lemma shows that such a $4$-cycle has a very restricted form: It consists of one unoriented edge and an oriented path with three edges.
	This allows us to represent the relevant $4$-cycles by $\bigo(n^3)$ triples of points.
	
\begin{figure}[h]
		\centering
		\begin{minipage}[t]{.24\linewidth}\centering
			\includegraphics[page=1,scale=0.8]{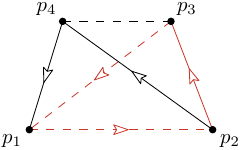}\\[2pt]
			{Case 1}
		\end{minipage}\hfill
		\begin{minipage}[t]{.24\linewidth}\centering
			\includegraphics[page=2,scale=0.8]{figures/3-2-one-unoriented.pdf}\\[2pt]
			{Case 2}
		\end{minipage}\hfill
		\begin{minipage}[t]{.24\linewidth}\centering
			\includegraphics[page=3,scale=0.8]{figures/3-2-one-unoriented.pdf}\\[2pt]
			{Case~3\\ with $(p_3,p_1)\in\oriented{E}$}
		\end{minipage}\hfill
		\begin{minipage}[t]{.24\linewidth}\centering
			\includegraphics[page=4,scale=0.8]{figures/3-2-one-unoriented.pdf}\\[2pt]
			{Case~3\\ with $(p_1,p_3)\in\oriented{E}$}
		\end{minipage}
		\caption{Visualization of the proof of \Cref{lem:3-2-one-unoriented}.}
		\label{fig:3-2-one-unoriented}
	\end{figure}

	\begin{lemma}\label{lem:3-2-one-unoriented}
		Let $C$ be a compatible $4$-cycle that contains an unoriented edge. If every compatible $3$-cycle that contains an unoriented edge is longer than $C$, then $C$ contains exactly one unoriented edge.
	\end{lemma}
	\begin{proof}
		We write $C=p_1\rightarrow p_2\rightarrow p_3\rightarrow p_4\rightarrow p_1$ in a direction in which it is compatible, i.e., every edge of $C$ is unoriented or oriented in this direction. 
		By assumption, $C$ contains an unoriented edge.
		Assume for contradiction that $C$ contains at least two unoriented edges.
		We consider the triangles $\Delta_{p_1p_2p_3}$ and $\Delta_{p_1p_3p_4}$. 
		In each of the following cases, one of them is compatible and contains an unoriented edge (see \Cref{fig:3-2-one-unoriented}). Since, by the triangle inequality, both have length at most $|C|$, this contradicts the assumption on $C$.
		
		\proofsubparagraph{Case 1:} A diagonal of $C$ is unoriented
		
		Let $p_1p_3$ be this diagonal. Then the triangle $p_1\rightarrow p_2\rightarrow p_3\rightarrow p_1$ is compatible, since each of the edges $p_1p_2$ and $p_2p_3$ is unoriented or oriented in the direction of $C$, and it contains the unoriented edge $p_1p_3$.
		
		\proofsubparagraph{Case 2:} Both diagonals are oriented, and two unoriented edges of $C$ share a point
		
		Let $p_2$ be this point, i.e., $p_1p_2$ and $p_2p_3$ are unoriented. Then $p_1p_3$ is the only oriented edge of $\Delta_{p_1p_2p_3}$. Hence, this triangle is compatible in the direction given by $p_1p_3$.
		
		\proofsubparagraph{Case 3:} Both diagonals are oriented, and no two unoriented edges of $C$ share a point
		
		Then $C$ contains exactly two unoriented edges, and they are opposite, say $p_1p_2$ and $p_3p_4$.
		If $(p_3,p_1)\in\oriented{E}$, then the triangle $p_1\rightarrow p_2 \rightarrow p_3\rightarrow p_1$ is compatible and contains the unoriented edge $p_1p_2$.
		If $(p_1,p_3)\in\oriented{E}$, then the triangle $p_1\rightarrow p_3 \rightarrow p_4\rightarrow p_1$ is compatible, since $p_4p_1$ is oriented in the direction of $C$, and it contains the unoriented edge $p_3p_4$.
	\end{proof}

	Instead of the single queue $\mathcal{Q}$, we use a min-priority queue $\mathcal{Q}_3$ for $3$-cycles and a min-priority queue $\mathcal{Q}_4$ that represents $4$-cycles, both keyed by the length of the cycles.
	\Cref{lem:3-2-length-condition,lem:3-2-one-unoriented} allow us to restrict them to the following \emph{candidates}: all compatible $3$-cycles that contain an unoriented edge and all compatible $4$-cycles that contain exactly one unoriented edge.
	Indeed, let $\ell$ be the minimum length of an admissible $3$- or $4$-cycle. By \Cref{lem:3-2-length-condition}, $\ell$ is also the minimum length of a compatible $3$- or $4$-cycle that contains an unoriented edge. If such a $3$-cycle has length $\ell$, then it is a candidate. Otherwise, every such $4$-cycle of length $\ell$ is shorter than every such $3$-cycle, and thus it is a candidate by \Cref{lem:3-2-one-unoriented}.
	Hence, a shortest candidate has length $\ell$ and is admissible by \Cref{lem:3-2-length-condition}, and choosing a $3$-cycle whenever some shortest candidate is a $3$-cycle realizes the tie-breaking rule.
	Whether a cycle is a candidate depends only on the orientations of its edges.
	Thus, the implementation compares the lengths of candidates only with each other and never with a value $3/2|\Delta^*(p,q)|$, and it does not even compute $|\Delta^*(p,q)|$. These values are only used in the analysis to show that the chosen cycle is admissible.
	This resolves the problem described at the beginning of the runtime analysis: For every ordered pair $(r,p)$, only a shortest candidate $4$-cycle of the form $p\rightarrow q\rightarrow r\rightarrow u\rightarrow p$ is relevant, regardless of $|\Delta^*(p,q)|$.
	We maintain the candidates as follows (compare to \Cref{alg:3-2-complete-graph}).
	
	\subparagraph*{$3$-cycles.}
	We insert all $\binom{n}{3}$ triangles into $\mathcal{Q}_3$ at the beginning, since initially all of them are candidates.
	No triangle is inserted later, since a triangle that has become incompatible or fully oriented never becomes a candidate again. Such a triangle is removed lazily, i.e., when it reaches the top of $\mathcal{Q}_3$; this can be checked in constant time.
	
	\subparagraph*{$4$-cycles.}
	A $4$-cycle with exactly one unoriented edge has the form $p\rightarrow q\rightarrow r\rightarrow u\rightarrow p$, where $pq$ is unoriented and $(q,r),(r,u),(u,p)\in\oriented{E}$.
	We do not store these cycles explicitly. Instead, we split such a cycle into the part $p\rightarrow q\rightarrow r$, which contains the unoriented edge, and the oriented path $r\rightarrow u\rightarrow p$. Among all oriented paths from $r$ to $p$ using two edges, only a shortest one is relevant.
	
	For every ordered pair $(r,p)$ of distinct points, let
	\[d_2(r,p)=\min\{|ru|+|up| \mid u\in P \text{ with } (r,u),(u,p)\in\oriented{E}\}\]
	be the length of a shortest $2$-edges-path from $r$ to $p$, and let $d_2(r,p)=\infty$ if there is no such path. Together with $d_2(r,p)$, we store the middle point $u$ of such a shortest path.
	Since edges are only added to $\oriented{E}$, the value $d_2(r,p)$ never increases.
	
	For every ordered pair $(r,p)$, we also maintain the possible first parts $p\rightarrow q\rightarrow r$ in a min-priority queue $\mathcal{M}(r,p)$:
	When an edge gets oriented as $(q,r)$ while $pq$ is unoriented, we insert the triple $(p,q,r)$ into $\mathcal{M}(r,p)$, keyed by  $|pq|+|qr|$.
	If $pq$ gets oriented later, the triple $(p,q,r)$ is removed lazily (see below). 
	Let $(p,q,r)$ be a triple in $\mathcal{M}(r,p)$ such that $pq$ is unoriented and $d_2(r,p)<\infty$, and let $r\rightarrow u\rightarrow p$ be a shortest oriented path with two edges.  Then $u\neq q$, since $(q,r)\in\oriented{E}$.
	Thus, $p\rightarrow q\rightarrow r\rightarrow u\rightarrow p$ is a $4$-cycle whose only unoriented edge is $pq$. Its length is $|pq|+|qr|+d_2(r,p)$, and no $4$-cycle of the above form that contains $p\rightarrow q \rightarrow r$ is shorter.
	
	Since $d_2(r,p)$ is the same for all triples $(p,q,r)$ in $\mathcal{M}(r,p)$, the minimum of $\mathcal{M}(r,p)$ yields the shortest cycle among them. 
	Thus, for each pair $(r,p)$ with $d_2(r,p)<\infty$ and $\mathcal{M}(r,p)\neq\emptyset$, it suffices to store the minimum $(p,q,r)$, called the \emph{representative} of $(r,p)$.
	These representatives are maintained in a global min-priority queue $\mathcal{Q}_4$, keyed by the length $|pq|+|qr|+d_2(r,p)$ of the corresponding $4$-cycle.
	In $\mathcal{Q}_4$, we update the representative of $(r,p)$ and its key  whenever $d_2(r,p)$ or the minimum of $\mathcal{M}(r,p)$ changes. 
	
	If $pq$ is oriented for the top representative $(p,q,r)$ of $\mathcal{Q}_4$, we remove $(p,q,r)$ from $\mathcal{M}(r,p)$ and update the representative of $(r,p)$ (or remove it if $\mathcal{M}(r,p)$ is empty). 
	Otherwise, it yields a shortest $4$-cycle with exactly one unoriented edge. 
	No $4$-cycle with exactly one unoriented edge is shorter:
	Every $4$-cycle $p'\rightarrow q'\rightarrow r'\rightarrow u'\rightarrow p'$ whose only unoriented edge is $p'q'$ has length at least $|p'q'|+|q'r'|+d_2(r',p')$. This is at least the key of the representative of $(r',p')$, since $(p',q',r')$ is still contained in $\mathcal{M}(r',p')$, and thus at least the key of $(p,q,r)$.
	
	\subparagraph*{Choosing the next cycle.} 
	In each iteration, we first remove the triangles that are incompatible or fully oriented from the top of $\mathcal{Q}_3$. Then, as long as $pq$ is oriented for the top representative $(p,q,r)$ of $\mathcal{Q}_4$, we update it as described above.
	Afterwards, the minimum of $\mathcal{Q}_3$ is a shortest candidate $3$-cycle, and the minimum of $\mathcal{Q}_4$ is a shortest candidate $4$-cycle, provided that such cycles exist.
	We choose the shorter one of the two minima, the $3$-cycle at ties. As shown above, this is a shortest admissible cycle.
	By \Cref{lem:3-2-all-oriented}, an admissible $3$- or $4$-cycle exists as long as some edge is unoriented, so at least one of the two queues is not empty.\\
	
	\begin{algorithm}[ht]
		\caption{Tournament with Dilation $3/2$.}\label{alg:3-2-complete-graph}
		\begin{algorithmic}
			\REQUIRE Set $P$ of $n$ points in a metric space
			\ENSURE Tournament $\oriented{K}=(P,\oriented{E})$ on $P$ with dilation at most $3/2$
			\STATE Insert all triangles into the min-priority queue $\mathcal{Q}_3$, keyed by their length.
			\STATE For every ordered pair $(r,p)$ of distinct points, set $d_2(r,p)=\infty$. Let $\mathcal{M}(r,p)$ be an empty min-priority queue; it stores triples $(p,q,r)$ keyed by $|pq|+|qr|$.
			\STATE Let $\mathcal{Q}_4$ be an empty min-priority queue that supports key changes. For every pair $(r,p)$ with $d_2(r,p)<\infty$ and $\mathcal{M}(r,p)\neq\emptyset$, it stores the minimum $(p,q,r)$ of $\mathcal{M}(r,p)$ keyed by $|pq|+|qr|+d_2(r,p)$. 
			\WHILE{there is an unoriented edge}
			\STATE Remove the triangles that are incompatible or fully oriented from the top of $\mathcal{Q}_3$.
			\STATE As long as $pq$ is oriented for the top representative $(p,q,r)$ of $\mathcal{Q}_4$, remove $(p,q,r)$ from $\mathcal{M}(r,p)$ and update the representative of $(r,p)$.
			\STATE Let $C$ be the shorter cycle of the minima of $\mathcal{Q}_3$ and $\mathcal{Q}_4$ (at ties, the $3$-cycle).
			\FORALL{unoriented edges of $C$}
			\STATE Orient the edge such that $C$ stays compatible, say as $(v,w)$.
			\STATE For each $p\in P\setminus\{v,w\}$ such that $pv$ is unoriented, insert $(p,v,w)$ into $\mathcal{M}(w,p)$.
			\FORALL{new oriented paths $r\rightarrow u\rightarrow p$ that contain $(v,w)$}
			\STATE If $|ru|+|up|<d_2(r,p)$, then set $d_2(r,p)=|ru|+|up|$.
			\ENDFOR
			\STATE For every pair $(r,p)$ such that $d_2(r,p)$ has decreased or $\mathcal{M}(r,p)$ has a new minimum, update the representative of $(r,p)$ in $\mathcal{Q}_4$.
			\ENDFOR
			\ENDWHILE
			\RETURN $\oriented{K}=(P,\oriented{E})$
		\end{algorithmic}
	\end{algorithm}
	
	As shown above, \Cref{alg:3-2-complete-graph} chooses in each iteration an admissible $3$- or $4$-cycle of minimum length. Thus, it is an implementation of the greedy algorithm, and the correctness proof applies.
	
	\subparagraph*{Running time and space.} 
	Each of the $\binom{n}{2}$ edges gets oriented exactly once.
	Orienting an edge as $(v,w)$ creates at most $n-2$ triples and at most $2(n-2)$ oriented paths with two edges, since at most $n-2$ oriented edges leave $w$ and at most $n-2$ oriented edges enter $v$.
	Hence, over the whole algorithm, there are $\bigo(n^3)$ triples and $\bigo(n^3)$ oriented paths with two edges.
	We bound the number of operations on the priority queues:
	\begin{itemize}
		\item Each of the $\binom{n}{3}$ triangles is inserted into $\mathcal{Q}_3$ once and removed at most once.
		\item Each triple $(p,q,r)$ is inserted into $\mathcal{M}(r,p)$ once and removed at most once.
		\item The representative of a pair $(r,p)$ is inserted into $\mathcal{Q}_4$, removed from it, or gets a new key only when $d_2(r,p)$ decreases, when a triple that is inserted into $\mathcal{M}(r,p)$ becomes its new minimum, or after a triple has been removed from $\mathcal{M}(r,p)$. Each decrease of a value $d_2(r,p)$ is caused by a different oriented path with two edges. Hence, each of these events occurs $\bigo(n^3)$ times, and each causes at most one operation on $\mathcal{Q}_4$.
	\end{itemize}
	In total, there are $\bigo(n^3)$ operations, and every priority queue contains $\bigo(n^3)$ elements at any time, so each operation takes $\bigo(\log n)$ time. For the key changes in $\mathcal{Q}_4$, we use a binary heap that stores for every pair $(r,p)$ the position of its representative.
	All other steps take constant time per triple, oriented path with two edges, or priority queue operation.
	Therefore, \Cref{alg:3-2-complete-graph} runs in $\bigo(n^3\log n)$ time.
	
	The values $d_2(r,p)$ require $\bigo(n^2)$ space, and the priority queues contain $\bigo(n^3)$ triangles, triples, and representatives in total. Hence, the algorithm uses $\bigo(n^3)$ space. 
	
	This completes the proof of \Cref{theo:3-2-alg-complete-graph}.
	
	\subsection{Tournament with Dilation $5/3$}\label{sec:5-3-tournament}
	
	The algorithm presented in \Cref{sec:3-2-tournament} uses $\bigo(n^3\log n)$ time and $\bigo(n^3)$ space.
	With a larger dilation of $5/3$, a logarithmic factor in the runtime can be saved and quadratic space suffices.
	
	\begin{citedtheorem}[\cite{BhoreBBCKMORS.ESA26,Kalb26.thesis}]
		\label{theo:5-3-alg-complete-graph}
		For every metric space $(P, | \cdot |)$ with $n$ points, an 
		orientation $\oriented{K}$ of the complete graph on $P$ can be 
		computed such that 
		\begin{itemize} 
			\item the oriented dilation of $\oriented{K}$ is at most $5/3$, and 
			\item for any two distinct points $p$ and $q$ in $P$, there exists a 
			cycle through $p$ and $q$ in $\oriented{K}$, whose length is at 
			most $5/3 | \Delta^*(p,q)|$ and that contains at most four edges.  
		\end{itemize} 
		Such an orientation can be computed in $\bigo(n^3)$ time using $\bigo(n^2)$ space.  
	\end{citedtheorem}
	
	The algorithm works as follows:
	\begin{enumerate}
		\item Sort all $m=\binom{n}{2}$ pairs of distinct points in $P$ in non-decreasing order of their distances. Denote the sorted sequence by $p_1q_1, p_2q_2, \ldots, p_mq_m$.
		\item For $i=1,\ldots,m$: If $p_iq_i$ has not been oriented yet and there is a compatible triangle incident to $p_iq_i$, orient $p_iq_i$ such that the smallest such triangle $\Delta_{p_iq_ip'}$ with $p'\in P\setminus\{p_i,q_i\}$ stays compatible. If there is no such triangle, orient $p_iq_i$ arbitrarily. Afterwards, orient every compatible triangle $\Delta_{p_iq_ip}$ with $p\in P\setminus\{p_i,q_i\}$ consistently.
	\end{enumerate}
	
	Each of the $m$ iterations considers $\bigo(n)$ triangles. Hence, the running time is $\bigo(n^3)$. Since the algorithm only stores the orientation of the complete graph, it uses $\bigo(n^2)$ space.
	
	While the algorithms for the $3/2$-tournament in \Cref{sec:3-2-tournament} and the $2$-tournament in~\cite{BuchinGKPRRW26.ESA23} process cycles sorted by their length, this algorithm follows a different greedy strategy: \linebreak
	We process all pairs of points sorted by length and orient adjacent triangles in a consistent manner. 
	Its analysis is a detailed case distinction based on the order in which the edges are oriented, showing that for any edge $pq$, the previously oriented edges can be combined into a sufficient small cycle through $p$ and $q$ containing at most $4$~edges. 
	
	For the proof of \Cref{theo:5-3-alg-complete-graph}, we refer to~\cite{Kalb26.thesis}. 
	There, it is also shown that the analysis is tight, i.e., there is a point set on which the algorithm computes a tournament of dilation exactly $5/3$.
	
		
		\section{Spanners of Linear Size}\label{sec:sparse-spanners}
		
\begin{figure}[h]
			\centering
			\begin{minipage}[t]{.24\linewidth}\centering
				\includegraphics[page=1]{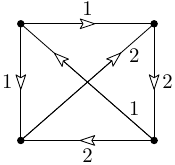}
			\end{minipage}
			\begin{minipage}[t]{.24\linewidth}\centering
				\includegraphics[page=2]{figures/K4-metric-1.5.pdf}
			\end{minipage}
			\begin{minipage}[t]{.24\linewidth}\centering
				\includegraphics[page=3]{figures/K4-metric-1.5.pdf}
			\end{minipage}
			\begin{minipage}[t]{.24\linewidth}\centering
				\includegraphics[page=4]{figures/K4-metric-1.5.pdf}
			\end{minipage}
			\caption{A metric point set, where every strongly connected orientation of the complete graph on $P$ is a $3/2$-tournament \cite{BuchinKRS24.EuroCG}.}
			\label{fig:K4-all-tournaments}
		\end{figure}

		In this section, we construct sparse oriented spanners of linear size for general metric spaces, with special attention to doubling spaces. 
		As shown in~\cite{BuchinGKPRRW26.ESA23}, there are point sets in the Euclidean space where no oriented $t$-spanner exists for $t<2\sqrt{3}-2 \approx 1.46$. 
		In \cite{BuchinKRS24.EuroCG}, a lower bound of $1.5$ is given for any metric point set (\Cref{fig:K4-all-tournaments} lists all its tournaments). The question arises as to which of these bounds apply to doubling spaces.  
		\begin{proposition}
			Let $(P, | \cdot |)$ be a metric space of doubling dimension at most~$\mathrm{d}$ with $\mathrm{d}\geq \log 3$. 
			The worst-case dilation of a minimum dilation spanner on $P$ is $3/2$.
		\end{proposition}
		
\begin{figure}[h]
			\centering
			\includegraphics{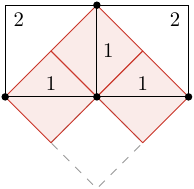}
			\caption{The point set from \cite{BuchinKRS24.EuroCG} (see \Cref{fig:K4-all-tournaments}) embedded in $(\mathbb{R}^2, L_1)$.  It is covered by the three $L_1$-balls of radius $1/2$.}
			\label{fig:K4-L1-norm}
		\end{figure}

		The upper bound follows from \Cref{theo:3-2-alg-complete-graph}. 
		For the lower bound, it suffices to show that
		the point set from \cite{BuchinKRS24.EuroCG} lies in a metric space of doubling dimension at most $\log 3$. 
		\Cref{fig:K4-L1-norm} shows its embedding in $(\mathbb{R}^2, L_1)$ (Manhattan distance). It is easy to see that every disc of radius $r$ can be covered with at most $3$ balls of radius $r/2$.\\
		
		\subsection{Sparsification of Tournaments}\label{sec:dense-to-sparse} 
		
		Given a tournament on a point set $P$ that contains for every two distinct points $p,q \in P$ an oriented cycle with $\bigo(1)$ edges whose length is at most $t |\Delta^*(p,q)|$, we show how to compute a sparse subgraph with oriented dilation $t + \varepsilon$. Thus, we reduce the number of edges from $\binom{n}{2}$ to $\bigo(n)$ while increasing the dilation only by a given parameter $\varepsilon$. 
		
		\begin{algorithm}
			\caption{Sparse $(t+\varepsilon)$-Spanner.}
			\label{alg:dense-to-sparse}
			\begin{algorithmic}
				\REQUIRE Set $P$ of $n$ points in a metric space that admits a WSPD with $m$ pairs, 
				a constant $c \in \mathbb{N}$, positive real numbers $\varepsilon<2, t \geq 1$, and 
				a tournament $\oriented{K}$ on $P$ such that for any pair $p,q\in P$ there is an oriented cycle through $p$ and $q$ with at most $c$ edges and length at most $t |\Delta^*(p,q)|$ 
				\ENSURE $(t+\varepsilon)$-spanner for $P$ with $\bigo(m)$ edges
				
				\STATE Compute an $s$-WSPD $\{A_i,B_i\}$ for $1 \leq i \leq m$ with $s=6+\frac{10t+6\varepsilon}{\varepsilon}$.
				\STATE $\oriented{E}=\emptyset$
				
				\FOR{$i=1$ \textbf{to} $m$}
				\STATE $\mathcal{A}= $ Pick $\min\{|A_i|,2\}$ arbitrary points of $A_i$ 
				\STATE $\mathcal{B}=$ Pick $\min\{|B_i|,2\}$ arbitrary points of $B_i$
				\FORALL{$pq\in \mathcal{A}\times \mathcal{B}$}   
				\STATE
				Depending on whether $(p,q)$ or $(q,p)\in \oriented{K}$, compute the shortest path $\Pi$ in $\oriented{K}$ with at most $c-1$ edges from $q$ to $p$ (or resp.\  from $p$ to $q$).
				\STATE Add all edges of $\Pi$ and $(p,q)$ (resp.\ $(q,p)$) to $\oriented{E}$.
				\ENDFOR
				\ENDFOR        
				\RETURN  oriented graph $\oriented{G}= (P,\oriented{E})$
			\end{algorithmic}
		\end{algorithm}
		
		The algorithm that computes such an orientation is given in 
		\cref{alg:dense-to-sparse}. 
		It first computes the WSPD for the given point set. 
		For each well-separated pair, we add up to four cycles with at most $c$ edges. 
		Therefore, we run the Bellman-Ford algorithm for only $c-1$ iterations, to  compute the shortest path in $\oriented{K}$ with at most $c-1$ edges between two given points. 
		Note that the returned graph $\oriented{G}$ is a subgraph of $\oriented{K}$.  Since we add at most four cycles with $c = \bigo(1)$ edges for $\bigo(n)$ pairs,  $\oriented{G}$ has $\bigo(cn) = \bigo(n)$ edges. 
		
		
		\begin{theorem}\label{theo:dense-to-sparse}
			Let $(P, | \cdot |)$ be a metric space with $n$ points that admits a WSPD with $m$ pairs constructible in $T(n)$ time. 
			Let $c \in \mathbb{N}$ be a constant and $t\geq 1$ and $0< \varepsilon < 2$ be real numbers. 
			Let $\oriented{K}$ be a tournament on $P$ such that for any $p,q\in P$ there is an oriented cycle through $p$ and $q$ with at most $c$ edges and length at most $t |\Delta^*(p,q)|$. 
			An oriented $(t+\varepsilon)$-spanner for $P$ with $\bigo(cm)$ edges can be constructed in $\bigo(mcn^2+T(n))$ time using $\bigo(n^2)$ space.
		\end{theorem}
		\begin{proof}
			Let $\oriented{G}=(P,\oriented{E})$ be the graph returned by \Cref{alg:dense-to-sparse}. 
			For any two points $p,q\in P$, we prove $\odil(p,q)\leq t+\varepsilon$. 
			The proof is by induction on the rank of $|pq|$ in the sorted sequence of all $\binom{n}{2}$ pairwise distances. 
			
			If $pq$ is a closest pair,
			then the WSPD contains the pair $\{\{p\},\{q\}\}$. Therefore, the edges of an oriented cycle through $p$ and $q$ whose length is at most $t |\Delta^*(p,q)|$ and which has $\bigo(1)$ edges are added to $\oriented{E}$. Hence, we have $\odil(p,q)\leq t\leq t+\varepsilon$.
			
			Assume that $pq$ is not a closest pair. 
			Let $\{A,B\}$ be the well-separated pair with $p\in A$ and $q\in B$. Let $\mathcal{A}\subseteq  A$ and $\mathcal{B}\subseteq B$ be the sets  selected by \Cref{alg:dense-to-sparse} during processing the pair $\{A,B\}$. 
			There are three cases.
			
			\proofsubparagraph{Case 1:} $p\notin \mathcal{A}$ and $q\notin \mathcal{B}$
			
			Since $p$ is not picked for $A$, it holds $|A|\geq 3$. Analogously, it holds $|B|\geq 3$. 
			Let $a,a'\in A\setminus\{p\}$ be the points picked for $A$ 
			and  $b,b'\in B\setminus\{q\}$  for $B$. 
			We prove 
			\[|C_{\oriented{G}}(p,q)|\leq |C_{\oriented{G}}(p,a)|+|C_{\oriented{G}}(a,b)|+|C_{\oriented{G}}(b,q)|\leq (t+\varepsilon)\cdot|\Delta^*(p,q)|.\]
			
			Due to \Cref{theo:wspd-properties}, it holds that $|pa|<|pq|$ and $|bq|<|pq|$. Thus, we apply induction to bound $|C_{\oriented{G}}(p,a)|$ and $|C_{\oriented{G}}(b,q)|$.
			Since $a\in \mathcal{A}$ and $b\in \mathcal{B}$, the returned graph $\oriented{G}$ contains an oriented cycle through $a$ and $b$ whose length is at most $t |\Delta^*(a,b)|$. This gives us
			\begin{equation*}
				|C_{\oriented{G}}(p,q)|\leq (t+\varepsilon) |\Delta^*(p,a)| + t |\Delta^*(a,b)| +  (t+\varepsilon) |\Delta^*(b,q)|.
			\end{equation*}
			Using \Cref{theo:wspd-properties}, it holds 
			\begin{equation*}
				|\Delta^*(p,a)| \leq |\Delta_{paa'}| \leq 3\cdot 2/s \cdot  |pq| \leq  3/s  |\Delta^*(p,q)|,
			\end{equation*}
			where the last inequality $|\Delta^*(p,q)|\geq 2 |pq|$ follows from the triangle inequality. 
			Analogously, $|\Delta^*(b,q)|$ is bounded by $3/s|\Delta^*(p,q)|$. 
			Again by \Cref{theo:wspd-properties} we bound
			\begin{align*}
				|\Delta^*(a,b)|& \leq |\Delta_{pab}| = |pa|+|ab|+|bp| \\
				&\leq 2/s |pq| + (1+4/s)|pq| + (1+2/s)|pq|= (2+8/s)|pq| \leq (1+4/s) |\Delta^*(p,q)|.
			\end{align*}
			Since $s= \frac{10t+6\varepsilon}{\varepsilon}$, we achieve in total
			\begin{align*}
				|C_{\oriented{G}}(p,q)|&\leq 2 (t+\varepsilon) 3/s |\Delta^*(p,q)| +t (1+4/s) |\Delta^*(p,q)|
				= \left(t+\frac{10t+6\varepsilon}{s}\right)|\Delta^*(p,q)|\\ 
				&\leq (t+\varepsilon)|\Delta^*(p,q)|
			\end{align*}
			and therefore $\odil(p,q)\leq t+\varepsilon$.

			\proofsubparagraph{Case 2:} $p\in \mathcal{A}$ and $q\notin \mathcal{B}$ or $p\notin \mathcal{A}$ and $q\in \mathcal{B}$
			
			We show the scenario in which $p\in \mathcal{A}$ and $q\notin \mathcal{B}$. The other case is analogous. 
			Since $q$ is not selected for $B$, it holds $|B|\geq 3$. 
			Analogously to Case 1, we show that
			\begin{align*}
				|C_{\oriented{G}}(p,q)|&\leq |C_{\oriented{G}}(p,b)|+|C_{\oriented{G}}(b,q)|\\
				&\leq t(1+4/s) |\Delta^*(p,q)|+(t+\varepsilon) 3/s |\Delta^*(p,q)|
				= \bigg(t+\frac{7t+3\varepsilon}{s}\bigg)|\Delta^*(p,q)| \\
				&\leq (t+\varepsilon)\cdot |\Delta^*(p,q)|
			\end{align*}
			for $s= \frac{10t+6\varepsilon}{\varepsilon}$ and therefore $\odil(p,q)\leq t+\varepsilon$.
			
			\proofsubparagraph{Case 3:} $p\in \mathcal{A}$ and $q\in \mathcal{B}$
			
			Since $p$ and $q$ are the points picked, the algorithm adds an oriented cycle through $p$ and $q$ whose length is at most $t |\Delta^*(p,q)|$. Therefore, we have $\odil(p,q)\leq t \leq t+\varepsilon$.\medskip
			
			For each of the $m$ well-separated pairs, we consider up to four pairs of points. For each, we compute their shortest path with at most $c-1$ edges. By using the Bellman-Ford algorithm, this takes $\bigo(c(n+|E|))$ time, where $|E|=\bigo(n^2)$ is the number of edges.
			The input, a tournament on $n$ points, requires $\bigo(n^2)$ space. 
			Therefore, a $(t+\varepsilon)$-spanner can be computed in $\bigo(mc n^2+T(n))$ time and $\bigo(n^2)$ space. Each well-separated pair contributes $\bigo(c)$ edges resulting in $\bigo(cm)$ edges in total.
		\end{proof}
		
		Note that the runtime of \Cref{alg:dense-to-sparse} may depend on the construction time and size of the WSPD. 
		For all metrics where a subquadratic-size WSPD is known, it can be constructed in $\bigo(n^2)$ time. 
		While linear-size WSPDs are known for Euclidean \cite{CallahanKosaraju95WSPD} and doubling metrics~\cite{Talwar04.WSPD}, it is open whether the unit-disk graph metric admits a WSPD with $\bigo(n)$ pairs~\cite{HRR25.WSPD}.

		In \Cref{sec:tournament}, we showed how to orient the complete graph on $P$ such that for any $p,q\in P$ there is an oriented cycle through $p$ and $q$ whose length is at most $5/3 |\Delta^*(p,q)|$ and which has at most four edges. 
		Thus, combining Theorems~\ref{theo:5-3-alg-complete-graph}, \ref{theo:3-2-alg-complete-graph} and \ref{theo:dense-to-sparse} leads to a sparse spanner with dilation $3/2 +\varepsilon$ or $5/3 +\varepsilon$ depending on runtime and space. 
		
		\begin{corollary}\label{theo:sparse-5-3-eps-spanner}
			Let $(P, | \cdot |)$ be a metric space with $n$ points that admits a WSPD with $\bigo(n)$ pairs constructible in $\bigo(n^3)$ time. 
			Given a real number $0<\varepsilon<2$, 
			\begin{itemize}
				\item an oriented $(3/2 +\varepsilon)$-spanner for~$P$ with $\bigo(n)$ edges can be constructed in $\bigo(n^3\log n)$ time and $\bigo(n^3)$ space, and
				\item an oriented $(5/3 +\varepsilon)$-spanner for~$P$ with $\bigo(n)$ edges can be constructed in $\bigo(n^3)$ time and $\bigo(n^2)$ space.
			\end{itemize}
		\end{corollary}
		
		\subsection{Sparse $(2+\varepsilon)$-Spanner for Doubling Metrics}\label{sec:sparse-2+eps}
		
		In this subsection, we prove the following result.
		\begin{theorem}\label{theo:2+eps-spanner}
			Given a set $P$ of $n$ points in a metric space with constant doubling dimension~$\mathrm{d}$ and a real number $0<\varepsilon<1$, an oriented $(2+\varepsilon)$-spanner for~$P$ with $(1/\varepsilon)^{\bigo(\mathrm{d})} n$ edges can be constructed in $(1/\varepsilon)^{\bigo(\mathrm{d})} n \log n$ time using $(1/\varepsilon)^{\bigo(\mathrm{d})} n$ space.
		\end{theorem}
		
		This spanner is constructed by the algorithm from \cite{BuchinKMOSRW25.SoCG}, which works as follows:
		\begin{enumerate}
			\item Compute the WSPD on the given point set.
			\item For two points of each well-separated pair, approximate a minimum perimeter triangle containing those points (see \Cref{theo:approx-triangle-queries}).
			\item Orient the undirected graph whose edge set consists of all edges of the approximated triangles, using the greedy algorithm of~\cite{BuchinKMOSRW25.SoCG} (see \Cref{theo:2+eps-orientation}).
		\end{enumerate}
		
		Since WSPDs exist for metric spaces with low doubling dimension (see \Cref{theo:wspd-doubling}) and the greedy algorithm in Step 3 applies to any metric space (see \Cref{theo:2+eps-orientation}), it remains only to extend the query in Step 2 to doubling spaces. 
		
		\begin{lemma}
			\label{theo:approx-triangle-queries}
			Let $P$ be a set of $n$ points in a metric space with constant doubling dimension~$\mathrm{d}$ and let $0<\varepsilon_1<2$ be a real number. 
			In $2^{\bigo(\mathrm{d})}n\log n$ time, $P$ can be preprocessed into a data structure of size $\bigo(n)$, such that, given any two distinct query points $p$ and $q$ in $P$, a $(1+\varepsilon_1)$-approximation of the triangle $\Delta^*(p,q)$ can be computed in $(1/\varepsilon_1)^{\bigo(\mathrm{d})}\log n$ time.
		\end{lemma}
		\begin{proof}
			Let the constants in \Cref{alg:approx-min-triangle} be equal to 
			$\varepsilon_2 = \varepsilon_1/2$, $\alpha = 4/\varepsilon_1$, and 
			$\varepsilon_3=\varepsilon_1/3$. 
			
			Let $p$ and $q$ be two distinct points in $P$. 
			We prove that \Cref{alg:approx-min-triangle} returns a $(1+\varepsilon_1)$-approximation of $\Delta^*(p,q)$.
			
			Throughout this proof, we denote the third point of $\Delta^*(p,q)$ by $r$. Let $p'$ be the $(1+\varepsilon_2)$-approximate nearest neighbor of $p$ in $P \setminus \{p,q\}$ that is computed by the algorithm. 
			By the triangle inequality, it holds
			\begin{equation} 
				\label{eq:approx-triangle-triangle-inequality} 
				|\Delta_{pqp'}| = |pq|+|qp'|+|pp'| \leq 2|pq|+2|pp'| . 
			\end{equation} 
			
			\proofsubparagraph{Case 1:} $|pp'| > \alpha |pq|$ 
			
			This case is equivalent to the Euclidean setting (compare to \cite{BuchinKMOSRW25.SoCG}). Consider \Cref{fig:1+eps-approx-triangle-case1}~\cite[Figure~2]{BuchinKMOSRW25.SoCG}. 
			Let $p^*$ be the exact nearest neighbor of $p$ in the set $P \setminus \{q\}$. Since $p'$ is a $(1+\varepsilon_2)$-approximate nearest neighbor of $p$ in $P \setminus \{q\}$, and $2|pr| \leq |\Delta^*(p,q)| $, we have 
			\[ |pp'| \leq (1+\varepsilon_2) |pp^*| \leq (1+\varepsilon_2) |pr|  
			\leq (1+\varepsilon_2) |\Delta^*(p,q)|/2 .
			\] 
			Combining this inequality with \Cref{eq:approx-triangle-triangle-inequality} and the assumption that 
			$|pp'| > \alpha |pq|$, we have 
			\[ |\Delta_{pqp'}| \leq (2+2/\alpha) |pp'| \leq 
			(1+1/\alpha) (1+\varepsilon_2) |\Delta^*(p,q)| . 
			\]
			Since $\varepsilon_2 = \varepsilon_1/2$, $\alpha = 4/\varepsilon_1$ and $\varepsilon_1 < 2$, 
			we have 
			\[|\Delta_{pqp'}| \leq (1+\varepsilon_1/4) (1 + \varepsilon_1/2) 
			| \Delta^*(p,q)| = 
			( 1+ 3 \varepsilon_1/4 + \varepsilon_1^2 / 8 ) | \Delta^*(p,q)|
			\leq (1 + \varepsilon_1)  | \Delta^*(p,q)|.\]
			
			\begin{figure}[h]
				\centering
				\includegraphics[page=1]{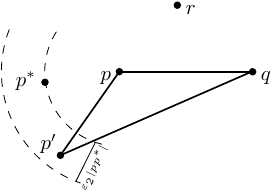}
				\caption{Visualization of Case 1 in the proof of \Cref{theo:approx-triangle-queries} \cite[Figure~2]{BuchinKMOSRW25.SoCG}: Let $p'$ be a $(1+\varepsilon_2)$-approximated nearest neighbor of $p$. Then $\Delta_{pqp'}$ is a $(1+\varepsilon_1)$- approximation of $\Delta^*(p,q)=\Delta_{pqr}$.}
				\label{fig:1+eps-approx-triangle-case1}
			\end{figure}
			
			\proofsubparagraph{Case 2:} $|pp'| \leq \alpha |pq|$
			
			Consider the ball $B$ with radius $3/2 \alpha \; |pq|$ 
			that is centered at $p$ as shown in \Cref{fig:1+eps-approx-triangle-case2}. 
			
			We first prove that the third point $r$ of $\Delta^*(p,q)$ lies in $B$. 
			Using \Cref{eq:approx-triangle-triangle-inequality}, the assumption that $|pp'| \leq \alpha |pq|$, 
			and the fact that $\alpha \geq 2$, we have 
			\[ |\Delta^*(p,q)| \leq |\Delta_{pqp'}| \leq (2+2\alpha) |pq|
			\leq 3 \alpha |pq| .
			\] 
			Since $2|pr| \leq |\Delta^*(p,q)| $, it follows that 
			$|pr| \leq 3/2 \alpha |pq|$ and, therefore, $r \in B$. 
			
			We cover $B$ with balls of radius $\varepsilon_3 |pq|$. 
			Let $C$ be the ball that contains $r$, let $c$ be the center of $C$, let $c^*$ be the exact nearest neighbor of $c$ in $P \setminus \{p,q\}$, and let $x_c$ be the $(1+\varepsilon_2)$-approximate nearest neighbor of $c$ that is computed by the algorithm.     
			We first prove an upper bound on the distance $|r x_c|$ of 
			\[ |r x_c| \leq |rc| + |c x_c| \leq |rc| + (1+\varepsilon_2) |cc^*|  
			\leq |rc| + (1+\varepsilon_2) |rc| = (2+\varepsilon_2) |rc|  
			\leq 3 |cr|,  
			\]
			where the last step follows from the fact that $\varepsilon_2<1$, since $\varepsilon_1<2$.     
			Since $r$  and $c$ are in the same ball of radius $\varepsilon_3 |pq|$ and $\varepsilon_3=\varepsilon_1/3$, it follows that 
			\[ |r x_c| \leq 3 \cdot \varepsilon_3/3 |pq| = 
			\varepsilon_1 |pq| \leq \varepsilon_1/2 |\Delta^*(p,q)|.
			\]
			where the last inequality $2 |pq| \leq |\Delta^*(p,q)|$ follows from the triangle inequality.
			
			Let $\Delta_{pqx_{c'}}$ be the triangle that is returned by the 
			algorithm. It holds that 
			\begin{align*}
				|\Delta_{pqx_{c'}}| &\leq |\Delta_{pqx_c}|  \leq  |pq| + |qr| + |r x_c| + |x_c r| + |rp|  = | \Delta^*(p,q)| + 2 |r x_c |  \\
				&\leq  (1+\varepsilon_1) | \Delta^*(p,q)| . 
			\end{align*}
			
			\begin{figure}[h]
				\centering
				\includegraphics[page=2]{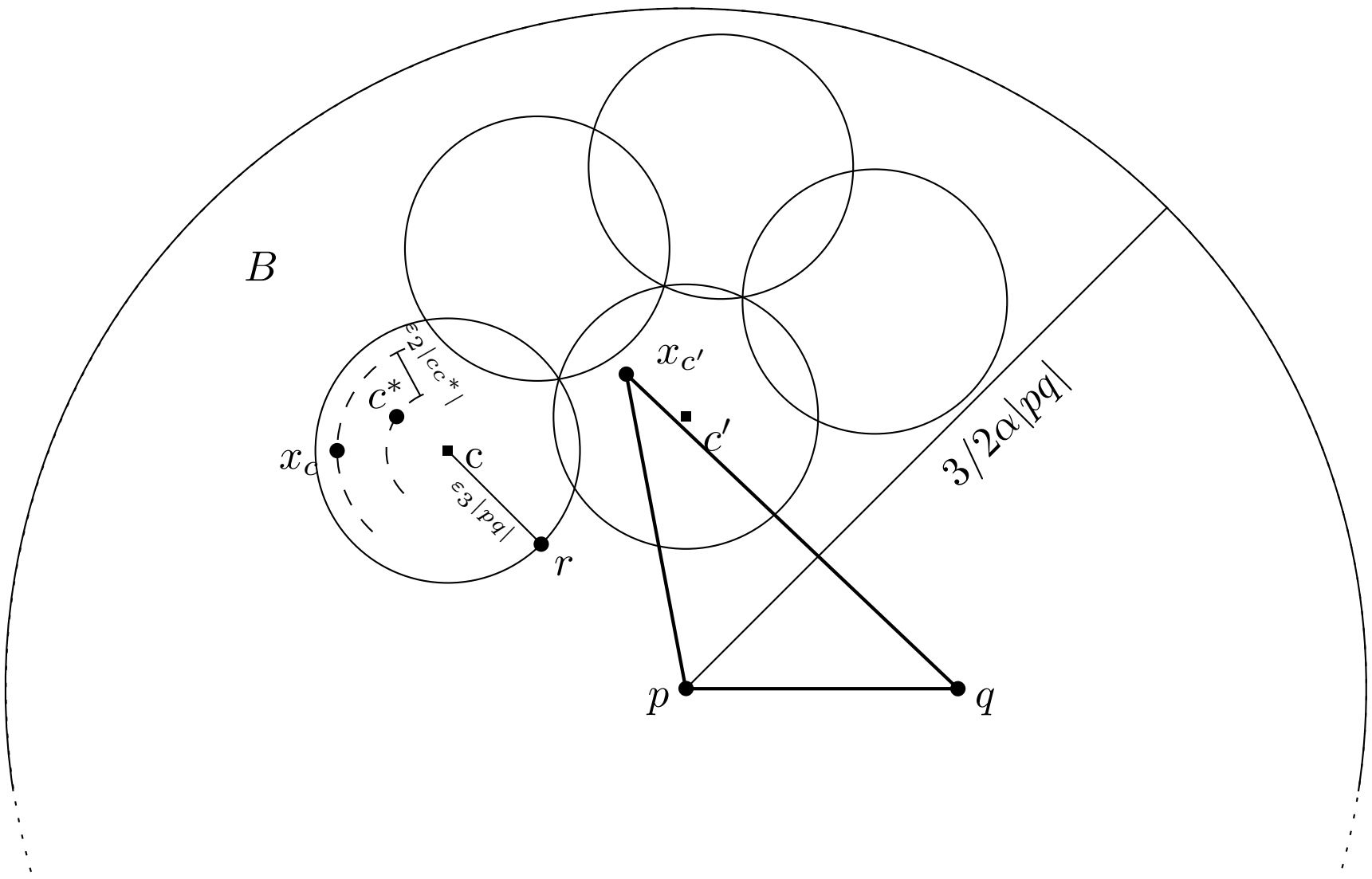}
				\caption{Visualization of Case 2 in the proof of \Cref{theo:approx-triangle-queries}: The third point $r$ of $\Delta^*(p,q)$ lies in the ball centered at $c$. Since $\Delta_{pq{x_{c'}}}$ is returned, we have $|\Delta_{pq{x_{c'}}}|$ $\leq |\Delta_{pq{x_c}}|$ where $x_{c'}$ and $x_c$ are $(1+\varepsilon_2)$-approximated nearest neighbors of $c'$ and~$c$.}
				\label{fig:1+eps-approx-triangle-case2}
			\end{figure}
			
			The algorithm performs two deletions and two insertions, each in $2^{\bigo(\mathrm{d})} \log n$ time.
			Since the space has doubling dimension $\mathrm{d}$, the ball $B$ of radius $3/2 \alpha |pq|$ is covered with $2^{\mathrm{d}} \cdot \frac{3/2 \alpha |pq|}{\varepsilon_3 |pq|}= (1/{\varepsilon_1})^{\bigo(\mathrm{d})}$ balls of radius $\varepsilon_3 |pq|$. 
			Thus, we run $(1/\varepsilon_1)^{\bigo(\mathrm{d})}$ approximate nearest neighbor queries. Each such query takes $2^{\bigo(\mathrm{d})} \log n+(1/\varepsilon_1)^{\bigo(\mathrm{d})}$ time (see \Cref{theo:nearest-neighbor-query}). 
			Thus, the entire query takes $(1/\varepsilon_1)^{\bigo(\mathrm{d})}\log n$ time.
		\end{proof}
		
		We approximate the minimum perimeter triangle by the following query (a detailed version of this algorithm is given in  \Cref{alg:approx-min-triangle}): 
		\begin{enumerate}
			\item  We compute an approximate nearest neighbor $p'$ of $p$. 
			\item If $p'$ is ``far'' from $p$, then $\Delta_{pqp'}$ is a suitable approximation of $\Delta^*(p,q)$. 
			\item Otherwise, the searched triangle lies in a ball $B$ of radius $1/\varepsilon |pq|$ centered at $p$. We cover $B$ by balls of radius $\varepsilon|pq|$.
			\item For each ball, we approximate a  nearest neighbor $x_c$ of the ball center.
			\item We return the smallest triangle $\Delta_{pq{x_c}}$ over all balls. 
		\end{enumerate}
		
		In Step 1, we require a point $p'$ which is not $q$, therefore we first delete and later reinsert $q$ in the point set (the same holds for $p$ and $q$ in Step 4). Thus, the used data structure is dynamic (see \Cref{theo:nearest-neighbor-query} \cite{CG06.ann}). 
		Alternatively, we could also approximate the $2$nd and $3$rd nearest neighbor. 
		
		\begin{algorithm}[h]
			\caption{$(1+\varepsilon_1)$-Approximation of the Minimum Perimeter Triangle.}
			\label{alg:approx-min-triangle}
			\begin{algorithmic}
				\REQUIRE Query points $p,q\in P$, positive reals $\varepsilon_1<2$, $\varepsilon_2$, $\varepsilon_3$, $\alpha>2$, data structure $M$ to approximate nearest neighbors
				\ENSURE Triangle $\Delta$ such that $|\Delta|\leq (1+\varepsilon_1)|\Delta^*(p,q)|$
				
				\STATE$ p'=$ $(1+\varepsilon_2)$-approximate nearest neighbor of $p$ (with $p'\neq q$)
				\STATE \textbf{if} $|pp'|>\alpha|pq|$, \textbf{then return} $\Delta_{pqp'}$
				\STATE \textbf{else} 
				\begin{ALC@g}
					\STATE Let $B$ be a ball of radius $3/2 \alpha|pq|$ centered at $p$ and covered with  balls of radius $\varepsilon_3 |pq|$
					\FORALL{balls covering $B$}
					\STATE $x_c=$ $(1+\varepsilon_2)$-approx.\ nearest neighbor of the ball center (which is neither $p$ nor $q$)
					\ENDFOR
					\RETURN the triangle $\Delta_{pqx_c}$ with the minimum perimeter across all balls
				\end{ALC@g}
			\end{algorithmic}
		\end{algorithm}
		
		The query and the proof of \Cref{theo:approx-triangle-queries} closely follow \cite{BuchinKMOSRW25.SoCG}, but adapting the approach to doubling spaces requires additional care in Step 3. 
		By the doubling property, every ball of radius $R$ can be covered with $\bigo((R/r)^{\mathrm{d}})$ balls of radius $r$. Thus, the number of considered balls is constant. However, computing such a cover is nontrivial for doubling spaces. 
		
		\begin{observation}
			Let $(P,|\cdot|)$ be a doubling space with $n$ points and doubling dimension $\mathrm{d}$.      
			Given a point $p\in P$ and two radii $R$ and $r<R$, we can compute a cover of the ball $B$ of radius $R$ centered at $p$ by balls of radius $r$ in $\bigo(\log n + (R/r)^{\mathrm{d}})$. 
		\end{observation}
		
		To compute this cover, we use the net-tree constructed in the spanner algorithm for the computation of the WSPD (see  \cite{Peled05.WSPD}).
		A node at level $i$ represents a set of points contained in a ball of radius $2^{-i}$ centered at a representative point in $P$. Computing the cover reduces to identifying all nodes at level $i$ with $2^{-i}= r$, whose representatives have at most distance $R+r$ to $p$. 
		Using the point-location properties of the net-tree, we can find the relevant ancestor node in $\bigo(\log n)$ time.
		
		
		\begin{citedlemma}[\textbf{~\cite[Lemma 3]{BuchinKMOSRW25.SoCG}}]\label{theo:2+eps-orientation}
			Let $(P,|\cdot|)$ be a finite metric space with $n$ points\footnote{The original statement \cite[Lemma~3]{BuchinKMOSRW25.SoCG} is for a Euclidean space, but its proof applies for any metric space.}. Let $\varepsilon_1>0$ be a real number and let $L$ be a list of $m$ point triples $(p,q;r)$, with $p$, $q$, and $r$ being pairwise distinct points in $P$. Assume that for each $(p,q;r)$ in $L$, 
			$ |\Delta_{pqr}| \leq (1+\varepsilon_1)|\Delta^*(p,q)|$. 
			Let $G=(P,E)$ be the undirected graph whose edge set consists of all edges of the $m$ triangles $\Delta_{pqr}$ defined by the triples $(p,q;r)$ in $L$.      
			In $\bigo(m (\log m + \log n))$ time, we can compute an orientation $\oriented{G}$ of 
			$G$, such that $\odil_{\oriented{G}}(p,q)\leq 2+2\varepsilon_1$ for each $(p,q;r)$ in~$L$. 
			In particular, for each $(p,q;r)$ in $L$, there exists a closed walk $C$ in $\oriented{G}$ containing $p$ and $q$ which consists of at most four edges and whose length is $|C|\leq (2+2\varepsilon_1)|\Delta^*(p,q)|$.\footnote{The number of edges is relevant for the proof of \Cref{theo:types-avg-spanner}. This guarantee is not in the original statement \cite[Lemma~3]{BuchinKMOSRW25.SoCG}, but can be inferred from its proof.} 
		\end{citedlemma}
		
		As our generalized triangle query still guarantees an approximation factor of $1+\varepsilon$, the algorithm from \cite{BuchinKMOSRW25.SoCG} computes a $(2+\varepsilon)$-spanner. Plugging in the runtime and space requirements for a WSPD (\Cref{theo:wspd-doubling}), an approximate nearest neighbor data structure (\Cref{theo:nearest-neighbor-query}) and minimum perimeter triangle approximation (\Cref{theo:approx-triangle-queries}) for doubling spaces, we obtain \Cref{theo:2+eps-spanner}.
		
		\section{Average Dilation Spanners}\label{sec:avg-spanner}
		
		This section presents the first construction of a sparse oriented spanner with average dilation $1+\varepsilon$ for sufficiently large point sets. 
		Our algorithm consists of the following steps:
		
		\begin{enumerate}
			\item Compute the WSPD on the given point set.
			\item For each singleton-singleton pair $\{\{p\},\{q\}\}$, approximate $\Delta^*(p,q)$ (see \Cref{theo:approx-triangle-queries}). 
			\item Orient the undirected graph whose edge set consists of all edges of the approximated triangles, using the greedy algorithm of~\cite{BuchinKMOSRW25.SoCG} (see \Cref{theo:2+eps-orientation}).
			\item Sort all well-separated pairs ascending by the distance of two representatives per pair. 
			\item For each non-singleton-singleton pair, we add at most five oriented edges.
		\end{enumerate}
		
		The novelty of our approach lies in how we adapt the framework of \cite{BuchinKMOSRW25.SoCG} to achieve an average dilation of $1+\varepsilon$. While Steps~1--3 follow~\cite{BuchinKMOSRW25.SoCG} (compare to \Cref{sec:sparse-2+eps}), the essential difference is that in that work, Step~2 was applied uniformly to all well-separated pairs, resulting in a worst-case (and average) dilation of $2+\varepsilon$. In contrast, the proposed algorithm treats singleton-singleton and non-singleton-singleton pairs separately.
		
		For singleton-singleton pairs, a dilation of $1+\varepsilon$ is impossible once minimum perimeter triangles overlap and their consistent orientations conflict.
		Even when using a $(1+\varepsilon)$-approximation instead of the minimum triangles, such conflicts are unavoidable. 
		However, since they are only a small portion of all well-separated pairs, their effect on the average dilation is negligible, as long as their dilation is constant.
		
		For non-singleton-singleton pairs, the edges oriented in Step~5 form a closed walk connecting points from both sets, ensuring a worst-case dilation of $1+\varepsilon$. 
		The main challenge is preserving previously constructed closed walks: orienting an edge for one pair must not alter any walk belonging to previous pairs.
		This is ensured by our processing order (Step~4) together with structural properties of the WSPD.
		
		
		\begin{algorithm}[ht]
			\caption{Sparse Average Dilation Spanner.}
			\label{alg:1+eps-avg-spanner}
			\begin{algorithmic}
				\REQUIRE Set $P$ of $n$ points in a metric space with constant doubling dimension $\mathrm{d}$, sufficiently large real number $s$, $\varepsilon_1<2$
				\ENSURE Oriented spanner on $P$ with average dilation $1 + \bigo(1/s) + s^{\bigo(\mathrm{d})}/n$ and $s^{\bigo(\mathrm{d})} n$  edges
				
				\STATE Compute an $s$-WSPD $\{A_i,B_i\}$ for $1 \leq i \leq m$; assume $|A_i|\leq |B_i|$ for all $i$.
				
				\STATE Compute a data structure on $P$ to approximate nearest neighbors~\cite{CG06.ann}.
				
				\STATE $L=\emptyset$
				
				\FORALL{singleton-singleton pairs $\{\{p\},\{q\}\}$}%
				\STATE $\Delta_{pqr}=$ $(1+\varepsilon_1)$-approximation of $\Delta^*(p,q)$ using  approx.\ nearest neighbors (\Cref{theo:approx-triangle-queries})%
				\STATE Add the point triple $(p,q;r)$ to $L$.
				\ENDFOR        
				\STATE  Orient the edges of the triangles in $L$ by the greedy algorithm of~\cite{BuchinKMOSRW25.SoCG}~(\Cref{theo:2+eps-orientation}).
				
				\STATE Sort all well-separated pairs $\{A_i,B_i\}$ by ascending distance of any $a_i\in A_i$ and $b_i\in B_i$.
				
				
				\FORALL{$\{A_i,B_i\}$ with $|B_i|\geq 2$  (in sorted order)}   
				\STATE Choose two arbitrary points of $B_i$. Let $b,b'$ be those points.
				\STATE Choose $\min(|A_i|,2)$ arbitrary points of $A_i$. Let $a$ (and $a'$, if $|A_i|>1$) be those points.
				\STATE \textbf{Note:} The following may change orientations of edges, set by the greedy algorithm.%
				\IF{$|B_i|=2$}
				\STATE \textbf{if} {$bb'$ is not oriented yet} \textbf{then} Orient $bb'$ arbitrarily.
				\STATE Orient $\Delta_{abb'}$ consistently preserving the orientation of $bb'$ (and adjusting the orientation of $ab$ and $ab'$ if necessary).
				\STATE \textbf{if} {$|A_i|=2$} \textbf{then} Orient $\Delta_{a'bb'}$ consistently preserving the orientation of $bb'$. 
				\ELSE
				\STATE Set the following orientations: $(a,b)$, $(b,a')$, $(a',b')$, $(b',a)$
				\ENDIF
				\ENDFOR
			\end{algorithmic}
		\end{algorithm}
		
		To show that \Cref{alg:1+eps-avg-spanner} constructs a sparse oriented spanner with average dilation~$1+\varepsilon$, first we bound the oriented dilation of two distinct points $p,q$.
		Let $\{A_i,B_i\}$ be the unique pair such that $p\in A_i$ and $q\in B_i$  or $p\in B_i$ and $q\in A_i$. 
		We bound the dilation of $p$ and $q$ according to whether $\{A_i,B_i\}$ is a singleton-singleton pair or not. 
		Later, we sum up the dilation of these types to get an upper bound on the average dilation.
		
		\begin{lemma}
			\label{theo:types-avg-spanner}
			Let $p$ and $q$ be two distinct points in $P$. Let $\oriented{G}$ be the graph returned by  \Cref{alg:1+eps-avg-spanner}. For a sufficiently large number $s\geq 30$, it holds
			\begin{itemize}
				\item $\odil(p,q)\leq 16$, if $\{\{p\},\{q\}\}$ is a well-separated pair, and 
				\item $\odil(p,q) = 1+\bigo(1/s)$, otherwise.
			\end{itemize}    
		\end{lemma}
		\begin{proof} 
			Let $\{A_i,B_i\}$ be the well-separated pair with $p\in A_i$ and $q\in B_i$ or $p\in B_i$ and $q\in A_i$.  W.l.o.g., let $p\in A_i$ and $q\in B_i$ and $|A_i|\leq |B_i|$.  
			Our proof uses induction on the sorted order of the well-separated pairs.
			
			\proofsubparagraph{Base case.} 
			The pair $\{A_1,B_1\}$ is a closest pair in $P$.
			Therefore, $\{A_1,B_1\}$ is the singleton-singleton pair $\{\{p\},\{q\}\}$. 
			
			Let $\oriented{G'}=(P,\oriented{E'})$ be the oriented graph 
			obtained by orienting the triangles in $L$.
			So,  $\oriented{G'}$ is an orientation of the undirected graph whose edge set consists of all edges of the approximated triangles of all singleton-singleton pairs of the WSPD. 
			By construction, the shortest closed walk $C_{\oriented{G'}}(p,q)$ in $\oriented{G'}$  containing $p$ and $q$ has at most $4$ edges (due to \Cref{theo:2+eps-orientation}).
			W.l.o.g., let 
			\[C_{\oriented{G'}}(p,q) = p \rightarrow q \rightarrow x \rightarrow y \rightarrow p ,\]
			for $x,y\in P\setminus\{p,q\}$. Further, due to \Cref{theo:2+eps-orientation} and $\varepsilon_1<2$, we have
			\[|C_{\oriented{G'}}(p,q)| = |pq|+|qx|+|xy|+|yp| \leq (2+2\varepsilon_1) |\Delta^*(p,q)| < 4 |\Delta^*(p,q)|.\]
			
			Since there is a unique pair $\{A_i,B_i\}$ such that $p\in A_i$ and $q\in B_i$, the edge $pq$ is oriented by the first loop and is not changed later. But the orientation of edges $qx$, $xy$, and $py$ might have flipped (at most once) in the second loop (see  \Cref{fig:basecase_of_lemma_10}).
			
			Assume the orientation of $xy$ is flipped during the second for-loop, i.e.\ $(x,y)\in \oriented{E'}$ and $(y,x)\in \oriented{E}$. 
			We show that $\oriented{G}$ contains a path from $x$ to $y$ whose length  is at most $(3+8/s)|xy|$.
			
			Let $\{A_j,B_j\}$ be the well-separated pair such that $y\in A_j$ and $x\in B_j$ or $x\in A_j$ and $y\in B_j$. We assume $|A_j|\leq |B_j|$. 
			If the orientation of $xy$ is flipped, then both $x$ and $y$ must have been chosen while processing the pair $\{A_j,B_j\}$. 
			Moreover, this can only happen during the second loop, implying that $|B_j|\geq 2$. 
			W.l.o.g., let  $y$ be chosen for $A_j$, say $y=a$,  and $x$ be chosen for $B_j$, say $x=b$. 
			Let $b'$ be the other point chosen for $B_j$ and $a'$ for $A_j$, if $|A_j|>1$. 
			
			If $|B_j|=2$, then the triangle $\Delta_{xyb'}$ is consistently oriented in $\oriented{G}$. Applying \Cref{theo:wspd-properties}, there is a path from $x$ to $y$  in $\oriented{G}$ of length 
			\[|xb'| + | b' y|\leq 2/s \cdot |xy| + (1+4/s) \cdot |xy| = (1+6/s) \cdot |xy|.\]
			
			If $|B_j|>2$, then $(y,x),(x,a'),(a',b'),(b',y)\in \oriented{E}$.
			Applying \Cref{theo:wspd-properties}, $\oriented{G}$ contains a path from $x$ to $y$ of length 
			\[|xa'|+|a' b'|+|b' y|\leq (1+2/s) |xy|+ (1+4/s) |xy| + (1+2/s) |xy|= (3+8/s) |xy|.\]
			
			We conclude that, if $(x,y)\in \oriented{E'}$ and $(y,x)\in \oriented{E}$, then $\oriented{G}$ contains a path from $x$ to $y$ whose length is at most $(3+8/s) |xy|$. 
			
			\begin{figure}[h]
				\centering
				\includegraphics[page=5,scale=.6]{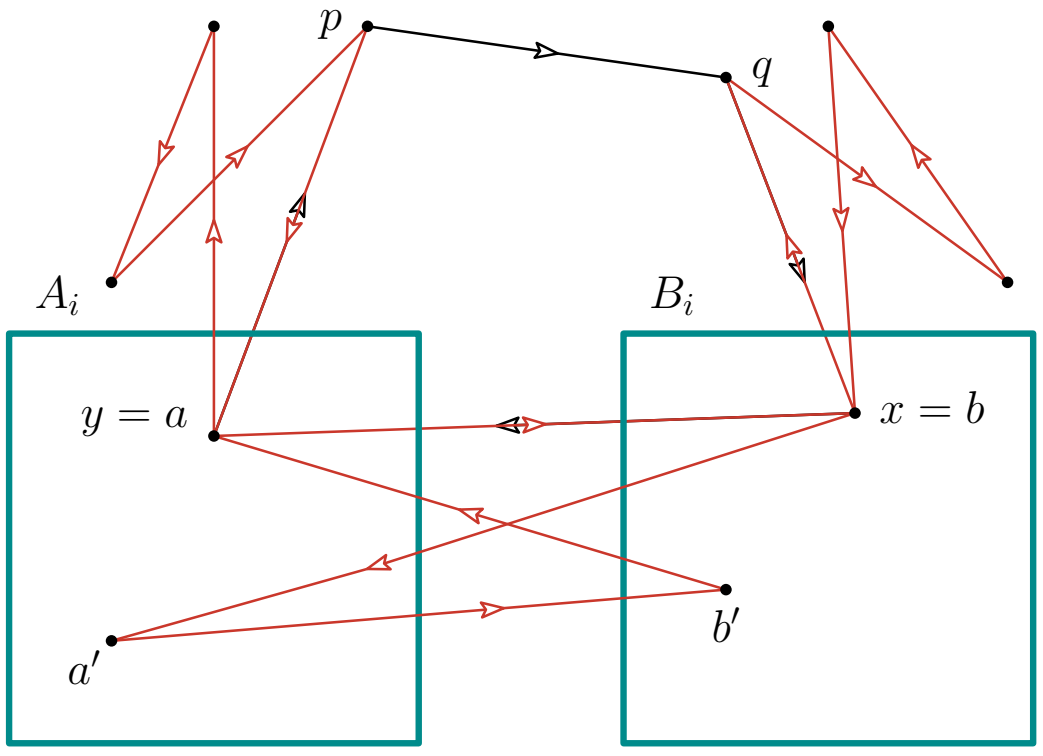}
				\caption{Illustration of the base case of \Cref{theo:types-avg-spanner}.}
				\label{fig:basecase_of_lemma_10}
			\end{figure}
			
			We proved the statement for the edge $xy$. The same argumentation applies for the edges $qx$ and $yp$. 
			Therefore, the shortest closed walk $C_{\oriented{G}}(p,q)$ in $\oriented{G}$  containing $p$ and $q$ has length
			\begin{equation*}
				|C_{\oriented{G}}(p,q)|\leq |pq|+(3+8/s) \cdot(|qx|+|xy|+|yp|)\leq (3+8/s) |C_{\oriented{G'}}(p,q)| \leq (3+8/s) \cdot 4 |\Delta^*(p,q)|.
			\end{equation*}
			
			For $s\geq 8$, we have
			\[ \odil(p,q)\leq (3+8/s) \cdot 4 \leq 4\cdot 4 = 16.\]
			
			\begin{figure}
				\centering
				\begin{tabular}{c c}
					\begin{minipage}{0.45\linewidth}\centering
						\includegraphics[page=1,width=0.95\linewidth]{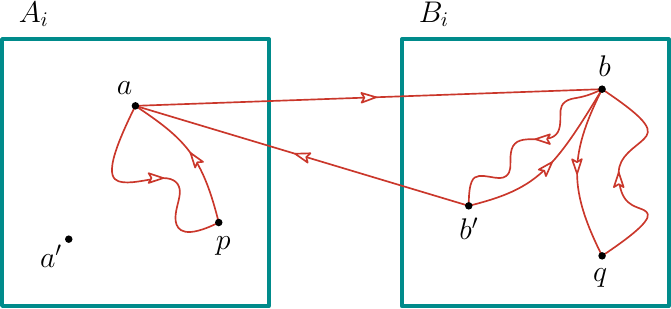}\\[1mm]
						Case 1
					\end{minipage}
					&
					\begin{minipage}{0.45\linewidth}\centering
						\includegraphics[page=2,width=0.95\linewidth]{figures/avg-spanner-proof.pdf}\\[1mm]
						Case 2
					\end{minipage}
					\\[12pt]
					\begin{minipage}{0.45\linewidth}\centering
						\includegraphics[page=3,width=0.95\linewidth]{figures/avg-spanner-proof.pdf}\\[1mm]
						Case 3
					\end{minipage}
					&
					\begin{minipage}{0.45\linewidth}\centering
						\includegraphics[page=4,width=0.95\linewidth]{figures/avg-spanner-proof.pdf}\\[1mm]
						Case 4 
						for $|A_i|=2$ and $|B_i|=2$
					\end{minipage}
				\end{tabular}
				\caption{Illustration of cases in the inductions step of \Cref{theo:types-avg-spanner}.}
				\label{fig:cases_of_lemma_10}
			\end{figure}
			
			\proofsubparagraph{Induction step.} 
			Let $b$ (and $b'$, if $|B_i|>1$) be chosen for $B_i$ and let $a$ (and $a'$, if $|A_i|>1$) be chosen for $A_i$. Note that for $|B_i|\geq 2$, it holds either $(a,b),(b',a)\in \oriented{E}$ or $(b,a),(a,b')\in \oriented{E}$. (The latter is only possible for $|A_i|\leq 2$.) 
			Note that, since there is a unique well-separated pair $\{A_i,B_i\}$ with $p\in A_i$ and $q\in B_i$, the orientations of $ab$ and $b'a$ are not changed in any later iteration. 
			We use these edges in a closed walk between $A_i$ and $B_i$. 
			We distinguish cases based on whether $p$ and/or $q$ are chosen by the algorithm while processing the pair $\{A_i,B_i\}$ (compare to \Cref{fig:cases_of_lemma_10}).
			
			\proofsubparagraph{Case 1:} $p\notin \{a,a'\}$ and $q\notin \{b,b'\}$ 
			
			In this case, it holds that $|A_i|\geq 3$ and $|B_i|\geq 3$. 
			We show
			\[|C_{\oriented{G}}(p,q)|\leq |C_{\oriented{G}}(p,a)| + |a b| + |C_{\oriented{G}}(b,q)|+ |C_{\oriented{G}}(b,b')| +  |b' a| \leq (1+148/s) |\Delta^*(p,q)|. \]
			
			Due to the order of the pairs (see \Cref{theo:wspd-sorting}), we apply induction to bound $|C_{\oriented{G}}(p,a)|$. 
			Since $1+148/s \leq 16$ for $s\geq 30$, we bound  
			\[|C_{\oriented{G}}(p,a)| \leq 16 |\Delta^*(p,a)|\]
			regardless whether $p,a$ is a singleton-singleton pair or not. 
			Analogously, we bound $|C_{\oriented{G}}(b,q)|$ and $|C_{\oriented{G}}(b,b')|$. 
			We apply \Cref{theo:wspd-properties} to bound $|a b|$ and $|b' a|$. So, we have 
			\[ |C_{\oriented{G}}(p,q)|\leq 16  |\Delta^*(p,a)| + (1+4/s)|pq| + 16  |\Delta^*(b,q)|+ 16  |\Delta^*(b,b')|+  (1+4/s)|pq|.\]
			
			Since $|A_i|\geq 3$, $|\Delta^*(p,a)|$ is at most the perimeter of any triangle with vertices $p$, $a$, and one other point in $A_i$.  Each of the three edges of such a triangle can be bounded using \Cref{theo:wspd-properties}. It holds that        
			\[ |\Delta^*(p,a)| \leq 3\cdot 2/s \cdot  |pq| \leq  3/s \cdot |\Delta^*(p,q)|,\]
			where the last inequality $|\Delta^*(p,q)|\geq 2 |pq|$ follows from the triangle inequality.
			Analogously, we bound $|\Delta^*(b,q)|$ and $ |\Delta^*(b,b')|$ each by $3/s|\Delta^*(p,q)|$. 
			We conclude 
			\[ |C_{\oriented{G}}(p,q)|\leq 3 \cdot 16 \cdot 3/s \cdot |\Delta^*(p,q)| + (1+4/s)|\Delta^*(p,q)|= (1+148/s)|\Delta^*(p,q)|.\]
			
			\proofsubparagraph{Case 2:} $p\notin \{a,a'\}$ and $q\in \{b,b'\}$ 
			
			In this case, it holds that $|A_i|\geq 3$ and therefore $|B_i|\geq 3$. W.l.o.g., let $q=b$. We show
			\[|C_{\oriented{G}}(p,q)|\leq |C_{\oriented{G}}(p,a)| + |ab| +|C_{\oriented{G}}(b,b')| +  |b' a| \leq (1+148/s) |\Delta^*(p,q)|. \]
			
			Since $|A_i|\geq 3$ and $|B_i|\geq 3$, we are in the set up as in Case~1. Therefore, length of $|C_{\oriented{G}}(p,q)|$ in Case~1 is an upper bound for this case.
			
			\proofsubparagraph{Case 3:} $p\in \{a,a'\}$ and $q\notin \{b,b'\}$ 
			
			In this case, it holds that $|A_i|\geq 1$ and $|B_i|\geq 3$.  W.l.o.g., let $p=a$. 
			We show 
			\[|C_{\oriented{G}}(p,q)|\leq |a b| + |C_{\oriented{G}}(b,q)|+ |C_{\oriented{G}}(b,b')| +  |b' a| \leq (1+148/s) |\Delta^*(p,q)|. \]
			
			Since $q\notin \{b,b'\}$, it holds $|B_i|\geq 3$. So, analogously to Case~1, we bound 
			$|C_{\oriented{G}}(b,q)|$ and $|C_{\oriented{G}}(b,b')|$ each by $16 \cdot 3/s |\Delta^*(p,q)|$. 
			We conclude 
			\[ |C_{\oriented{G}}(p,q)|\leq 2 \cdot 16 \cdot 3/s|\Delta^*(p,q)| + (1+4/s)|\Delta^*(p,q)|\leq (1+148/s)|\Delta^*(p,q)|.\]
			
			\proofsubparagraph{Case 4:} $p\in \{a,a'\}$ and $q\in \{b,b'\}$ 
			
			In this case, it holds that $|A_i|\geq 1$ and $|B_i|\geq 1$.  W.l.o.g., let $p=a$ and  $q=b$. 
			
			If $|B_i|=1$ and thus $|A_i|= 1$, then  $\{\{p\},\{q\}\}$ is a singleton-singleton pair. 
			Note that for the proof of the base case we only used the fact that $\{\{p\},\{q\}\}$ is a singleton-singleton pair (not that $pq$ is the closest pair). Therefore, the same argumentation as in the base case applies here. Hence, it holds $\odil(p,q)\leq 16$.
			
			For $|B_i|= 2$, the triangle $\Delta_{abb'}$ (and the triangle $\Delta_{a'bb'}$, if $|A_i|=2$) is oriented consistently when processing the pair $\{A_i,B_i\}$. 
			Note that, if $bb'$ is oriented already, this does not change its orientation. 
			Let $\{A_j,B_j\}$ be the pair such that  $b\in A_j$ and $b'\in B_j$ or $b'\in A_j$ and $b\in B_j$. 
			Due to the order of the pairs, it holds $j < i$ (\Cref{theo:wspd-sorting}). Therefore, the orientation of $bb'$ is not changed in any later iteration and thus $\Delta_{abb'}$, consistently oriented in $\oriented{G}$, is a closed walk in $\oriented{G}$ containing $p$ and $q$. Applying \Cref{theo:wspd-properties}, we have
			\begin{align*}
				|C_{\oriented{G}}(p,q)|&\leq |\Delta_{abb'}|  = |a b| + |b b'| + |b' a|\\
				&\leq (1+4/s) |pq| + 2/s |pq| + (1+2/s) |pq| 
				\leq (1+4/s) |\Delta^*(p,q)|.
			\end{align*}
			
			If $|B_i|\geq 3$, then, analogously to Case~3, we bound 
			\begin{align*}
				|C_{\oriented{G}}(p,q)|&\leq |a b| + |C_{\oriented{G}}(b,b')| +  |b' a|\\
				&\leq  16 \cdot 3/s |\Delta^*(p,q)| + (1+4/s)|\Delta^*(p,q)|\leq (1+148/s)|\Delta^*(p,q)|.\qedhere
			\end{align*}
		\end{proof}
		
		\begin{theorem}
			\label{theo:1+eps-avg-spanner}
			Let $(P, | \cdot |)$ be a metric space with $n$ points and constant doubling dimension~$\mathrm{d}$. Given a sufficiently large  number $s$, an oriented graph for~$P$ with average dilation $1 + \bigo(1/s) + s^{\bigo(\mathrm{d})}/n$ and $s^{\bigo(\mathrm{d})} n$ edges can be constructed in $s^{\bigo(\mathrm{d})} n \log n$ time using $s^{\bigo(\mathrm{d})} n$ space. 
		\end{theorem}
		\begin{proof}
			Let $\oriented{G}$ be the graph returned by \Cref{alg:1+eps-avg-spanner}. 
			Due to \Cref{theo:types-avg-spanner}, we have $\odil_{\oriented{G}}(p,q)\leq 16$ for a singleton-singleton pair and $\odil_{\oriented{G}}(p,q)\leq 1+\bigo(1/s)$ otherwise. 
			Let $m=s^{\bigo(\mathrm{d})} n$ be the total number of pairs and $m'\leq m$ the number of singleton-singleton pairs. It holds 
			\begin{align*}
				\sum_{p\neq q} \odil(p,q)&\leq 16 m' + \left( \binom{n}{2}-m'\right)(1+\bigo(1/s))
				\leq 16 m + \binom{n}{2} (1+\bigo(1/s)) \\ 
				&= s^{\bigo(\mathrm{d})} n + (1+\bigo(1/s)) \binom{n}{2}.
			\end{align*}
			Therefore, the average dilation of $\oriented{G}$ is 
			\[\frac{1}{\binom{n}{2}}\sum_{p\neq q} \odil(p,q)\leq 1 + \bigo(1/s)+s^{\bigo(\mathrm{d})}/n. \]
			
			Computing a WSPD costs $s^{\bigo(\mathrm{d})} n+ 2^{\bigo(\mathrm{d})} n  \log n$ time and $s^{\bigo(\mathrm{d})}  n$ space~\cite{Peled05.WSPD}. 
			We use the data structure of Cole and Gottlieb~\cite{CG06.ann} to approximate nearest neighbors. Its construction takes $2^{\bigo(\mathrm{d})}n \log n$ time and it uses $\bigo(n)$ space. 
			For each of the $s^{\bigo(\mathrm{d})} n$ singleton-singleton pairs, we approximate $\Delta^*(p,q)$ in $s^{\bigo(\mathrm{d})}\log n$ time (\Cref{theo:approx-triangle-queries}). Therefore, computing the list $L$ of $s^{\bigo(\mathrm{d})} n$ triples costs $s^{\bigo(\mathrm{d})} n \log n$ time and orienting those costs $s^{\bigo(\mathrm{d})} n \log n$ time (\Cref{theo:2+eps-orientation}).  
			We sort the $s^{\bigo(\mathrm{d})} n$ pairs of the WSPD in $s^{\bigo(\mathrm{d})} n\log n$ time. 
			For each of the $s^{\bigo(\mathrm{d})} n$ non-singleton-singleton pairs, we add oriented edges in $\bigo(1)$ time.  
			Therefore, \Cref{alg:1+eps-avg-spanner} takes $s^{\bigo(\mathrm{d})} n \log n$ time and $s^{\bigo(\mathrm{d})}  n$ space. 
		\end{proof}   
		
		Depending on the choice of $s$, \Cref{theo:1+eps-avg-spanner} offers different guarantees. 
		For example, if $\varepsilon$ is a constant and $s = \Theta(1/\varepsilon)$, the average dilation is $1 + \varepsilon + \bigo(1/n)$ and the number of edges is $\bigo(n)$. 
		If $s = n^{1/(\mathrm{d}+1)}$, the average dilation is $1 +\bigo(1/n^{1/(\mathrm{d}+1)})$ and the number of edges is $\bigo(n^{(2\mathrm{d}+1)/(\mathrm{d}+1)}) = o(n^2)$. 
		If $s = (\log\log n)^{1/\mathrm{d}}$, the average dilation is  $1 + \bigo(1/(\log\log n)^{1/\mathrm{d}}) = 1+o(n)$ and the number of edges is $\bigo(n \log\log n)$. 
		
		\section{Discussion}
		
		%
		%
		
		\subparagraph{Tournaments} We presented an algorithm that returns a tournament on a given metric point set of size $n$ with dilation $3/2$ in $\bigo(n^3\log n)$ time, and an algorithm that returns a tournament with dilation $5/3$ in cubic time. 
		
		This settles the worst-case dilation $t$ of a minimum dilation spanner for metric point sets, also in doubling spaces: It holds $t=3/2$ (compare to~\cite{BuchinKRS24.EuroCG}). For Euclidean point sets, the bounds $2\sqrt{3}-2\leq t \leq 3/2$ remain (compare to~\cite{BuchinGKPRRW26.ESA23}). It remains open whether this gap can be closed. Further, can a tournament with dilation $3/2$ be computed in $\bigo(n^3)$ time or using $\bigo(n^2)$ space?
		
		The authors in~\cite{BuchinKMOSRW25.SoCG} prove that, given an arbitrary undirected graph, it is NP-hard to compute a minimum-dilation orientation, but this proof does not apply to complete graphs. The hardness of computing a minimum dilation tournament is an open problem. 
		
		In the tournaments returned by our algorithms, for any two points $p,q$ there exists an oriented cycle through $p$ and $q$, whose length is at most $3/2 |\Delta^*(p,q)|$ (or $5/3 |\Delta^*(p,q)|$, respectively) and which has at most $4$ edges. The latter is tight, since every tournament on four points has a pair whose shortest closed walk has four edges. 
		The following question arises: Is there a minimum dilation tournament on every point set such that the shortest oriented cycle for every pair has either $3$ or $4$ edges? 
		
		\subparagraph{Spanners of linear size} 
		To obtain sparse oriented spanners with dilation $3/2+\varepsilon$, we showed how to sparsify a tournament with dilation $t$ while increasing the dilation to at most $t + \varepsilon$. This makes computing minimum dilation tournaments even more relevant.
		
		However, relying on tournaments inherently leads to algorithms that use at least quadratic space and at least quadratic running time. 
		A natural question is whether this can be avoided. Can we compute a sparse oriented spanner with dilation less than~$2$ using subquadratic space? Or even using subquadratic (or for now, merely subcubic) running time?
		
		We generalized the $(2+\varepsilon)$-spanner from \cite{BuchinKMOSRW25.SoCG} to doubling spaces. More generally, the algorithm applies to metric spaces that admit a WSPD, support approximate nearest-neighbor queries on a dynamic point set, and have restricted growth. It would be interesting to study oriented spanners in other metrics with these properties. 
		
		Our construction of a spanner with average dilation $1+\varepsilon$ shows that the main obstacle for the $(2+\varepsilon)$-spanner lies in singleton-singleton pairs. Our tournament algorithms are not applicable, because the proofs of their dilation critically depend on the orientation of a complete graph. 
		

		\subparagraph{Average dilation spanners} 
		We presented an algorithm for computing a sparse graph with oriented average dilation $1 + \varepsilon$ for sufficiently large point sets in doubling spaces. 
		Besides computing oriented spanners with small average dilation, there are other intriguing problems related to average dilation. For example, as done in~\cite{ChengKLS10.avgdil} for undirected cycles and plane graphs, an interesting open problem is to compute or approximate the average dilation of a given (oriented) graph. 
		
		
		\bibliography{bibliography}
		
		\section*{AI Statement}
		No AI tools were used in the conference version of this paper~\cite{BhoreBBCKMORS.ESA26}.\\ 
		In the present version, generative AI was used only for the algorithm achieving dilation~$3/2$ (\Cref{theo:3-2-alg-complete-graph}). The authors verified the correctness and rewrote the proof. 
		The authors take full responsibility for the integrity, accuracy, and originality of all results in this paper.
		
	\end{document}